\pdfoutput=1
\documentclass[11pt]{article}
\usepackage[margin=1in]{geometry}
\usepackage{amsmath,amssymb,amsthm,bm}
\usepackage{graphicx,booktabs,algorithm,algpseudocode}
\usepackage[numbers]{natbib}
\usepackage[section]{placeins}
\usepackage{authblk}
\usepackage{hyperref}

\newtheorem{theorem}{Theorem}
\newtheorem{proposition}{Proposition}
\newtheorem{corollary}{Corollary}
\theoremstyle{definition}
\newtheorem{definition}{Definition}
\newtheorem{remark}{Remark}

\newcommand{\R}{\mathbb{R}}
\newcommand{\one}{\mathbf{1}}
\DeclareMathOperator{\spn}{span}

\title{\rule{\textwidth}{4pt}\par\vspace{8pt}{\bfseries Protecting Tumour Signal from Intensity Correction Preprocessing in MRI and Ultrasound: Theory of Hidden Spatial Confounding, Evidence~and~Practical~Rules\par}\vspace{4pt}\rule{\textwidth}{4pt}}
\author[ ]{\textbf{Amin Abed}}
\affil[ ]{Department of Community Health and Epidemiology}
\affil[ ]{Faculty of Medicine, Dalhousie University}
\affil[ ]{Canada}
\affil[ ]{\texttt{Amin.Abed@Dal.ca}}
\date{}

\begin{document}
\maketitle

\begin{abstract}
Intensity correction precedes almost every quantitative analysis of tumour images. It fits a smooth field to the image and removes it, assuming the tissue contributes nothing smooth. A tumour breaks this assumption, and correction then becomes a hidden source of spatial confounding. We show that the fitted field contains an exact copy of part of the tumour signal, that the share removed is bounded by lesion size relative to knot spacing in each direction, and that a depth only field leaves every lateral contrast unchanged. When the lesion lies in the field space, no method can separate the two from the image alone. Because larger lesions lose more, a corrected intensity feature becomes partly a measure of size. On 300 adult glioma volumes from BraTS 2023, N4 at its default setting removed a median of 52\% of tumour contrast, more for larger tumours. Knots wide relative to the tumour raised whole tumour Dice from 0.26 under the default to 0.50 and enhancing tumour sensitivity from 0.78 to 0.91. On 252 breast ultrasound images from BrEaST, a flexible field removed 48\% of lesion contrast and 87\% to 90\% of the column below the lesion, while depth only correction removed none. After flexible correction, echogenicity gained an apparent diagnostic accuracy (AUC 0.51 to 0.66) that disappeared after adjusting for lesion size. The results give simple rules. Set the knot spacing to two to three times the lesion diameter, correct ultrasound along depth only, check what the correction removes by fitting it with and without the lesion, and report intensity features with and without adjustment for size.
\end{abstract}


\section{Introduction}

Images used for tumour detection and diagnosis carry smooth intensity variation that does not come from the tissue. In magnetic resonance imaging it arises from the receive coils and the transmit field. In ultrasound it arises from attenuation with depth, the focal zone and the time gain compensation set by the operator. Quantitative pipelines remove it first. Many correction methods exist, reviewed by \citet{belaroussi2006intensity} and \citet{vovk2007review}. In brain MRI the standard tool is N4 \citep{tustison2010n4}, the successor of N3 \citep{sled1998n3}, which fits a smooth B-spline surface to the log image and subtracts it. Other methods estimate the field jointly with a tissue segmentation \citep{wells1996adaptive, zhang2001segmentation, ashburner2005unified}, and the same joint approach has been adapted to ultrasound \citep{xiao2002segmentation}. In ultrasound, depth gain curves, smooth two dimensional normalisation and local contrast normalisation play the same role \citep{noble2006ultrasound, xian2018automatic}. Correction is also a standard step before radiomic feature extraction \citep{lambin2012radiomics, gillies2016radiomics, um2019impact, li2021impact}, and before training segmentation networks such as those benchmarked in the BraTS challenges \citep{menze2015brats, bakas2017advancing, baid2021rsna, isensee2021nnunet}. The BraTS preprocessing pipeline in CaPTk \citep{davatzikos2018captk} applies N4 only as a temporary step to improve registration and releases the images without it \citep{captk_brats}, so intensity correction is left to each user, and many groups apply N4 themselves before training. In each case the field is estimated from an image that contains the tumour.

A tumour is spatially coherent, and a large lesion varies on the same scale as the field. The fitted field then contains part of the tumour, and the corrected image has lost it. Every later step, whether a segmentation model, a radiomic feature or a regression of disease status on image features, works with what remains. Studies of preprocessing in radiomics have shown that bias correction changes feature values and their reproducibility across scanners \citep{um2019impact, li2021impact}, but they treat this as a question of harmonisation and do not ask how much of the lesion itself is removed.

This is a form of spatial confounding. In spatial regression, a smooth random effect and a spatially smooth covariate compete for the same variation, so the covariate effect is attenuated or its uncertainty is misstated \citep{reich2006effects, hodges2010adding}. Restricted spatial regression resolves the competition by making the random effect orthogonal to the covariates \citep{reich2006effects, hughes2013dimension}, a choice later shown to give overconfident inference \citep{hanks2015restricted, khan2022restricted}. The amount of confounding depends on the spatial scale of the covariate relative to the smooth term \citep{paciorek2010importance}, and recent work separates the confounded part of a covariate from the rest \citep{dupont2022spatial}. Intensity correction makes the mirror image choice. It makes the covariates orthogonal to a smooth subspace before any model sees them. The two literatures have developed separately.

\begin{figure}[!htbp]
\centering
\includegraphics[width=\textwidth]{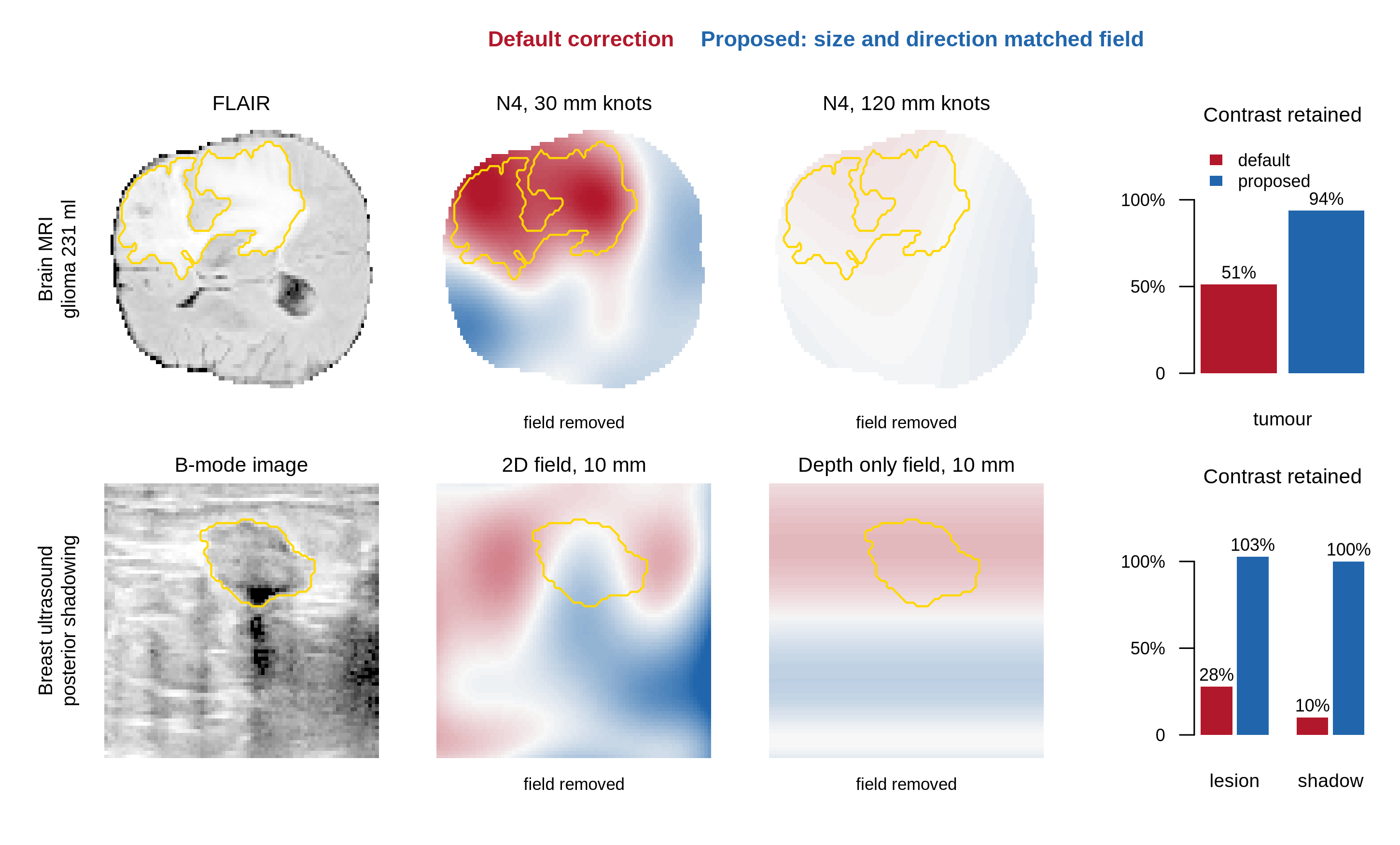}
\caption{Fields removed by default correction and by the proposed size and direction matched correction, for an adult glioma (top, FLAIR) and a breast lesion with posterior shadowing (bottom). Yellow: expert outline. Right: share of contrast retained.}\label{fig:overview}
\end{figure}

This paper addresses a problem that is present in most tumour imaging pipelines and is rarely checked. It gives a theory of what intensity correction removes, warns where the default settings remove much of the tumour, and shows that corrections chosen by the theory keep the tumour signal and improve detection, in two imaging modalities with different nuisance fields. Section~\ref{sec:theory} gives exact expressions for the share of tumour signal removed and bounds it by lesion size relative to knot spacing. It extends the bound to anisotropic fields, which explains why posterior shadowing in ultrasound is especially vulnerable and why depth only correction is safe. It shows that a model fitted to corrected features is the spatial model with an unpenalised smooth term, gives the identification limit that no prior can overcome, and shows how size dependent absorption turns an intensity feature into a partial measure of size. Section~\ref{sec:methods} describes the corrections compared and how absorption is measured. Section~\ref{sec:mri} tests the theory on adult gliomas from the BraTS 2023 challenge \citep{baid2021rsna, menze2015brats, karargyris2023medperf}, in a simulation with known fields and in three dimensional real volumes. Section~\ref{sec:us} tests it on 252 breast ultrasound images from the BrEaST dataset \citep{pawlowska2024breast}, including a stress test with a known added field, a rule for choosing the field stiffness, the size artefact in diagnostic accuracy, and lesion detection. The paper does not propose a new detector. It changes the input that every detector receives, so the gains apply to simple and deep detectors alike. Figure~\ref{fig:overview} shows the problem and the remedy on one image from each modality. For a 231 ml glioma from BraTS 2023, the default N4 field with 30 mm knots contains a copy of the tumour, and the corrected image keeps 51\% of the tumour contrast. With 120 mm knots the field is nearly flat over the tumour, and 94\% is kept. For a malignant breast lesion with posterior shadowing from BrEaST, a flexible two dimensional field with 10 mm knots follows the lesion and its shadow, keeping 28\% of the lesion contrast and 10\% of the shadow, while a field that varies only with depth keeps both in full. Contrast is measured against normal brain in MRI and against tissue beside the lesion at the same depths in ultrasound.

\section{Theory}\label{sec:theory}

\subsection{Setting}

Let $M$ be the set of $N$ pixels or voxels inside the scanned region. For one image, write the log intensity as
\begin{equation}\label{eq:model}
\ell = \mu + t + f + \varepsilon, \qquad \varepsilon \sim N(0, \sigma^2 I_N),
\end{equation}
where $\mu$ is normal tissue, $t$ is tumour signal (zero outside the lesion), $f$ is the log field and $\varepsilon$ is noise. The field is smooth and, physically, independent of $t$. In ultrasound, $t$ includes the posterior shadowing or enhancement below a lesion, which is part of its diagnostic appearance.

A linear correction estimates the field as $\hat f = S\ell$ for a fixed $N \times N$ smoother $S$ and returns $\tilde\ell = \ell - \hat f$. The main case is least squares projection onto a spline space. Let $B \in \R^{N \times p}$ hold a tensor product cubic B-spline basis with knot spacing $h$, and let
\begin{equation}\label{eq:proj}
S = P_B = B (B^\top B)^{-1} B^\top .
\end{equation}
N4 refines its mesh by doubling the number of knot intervals at each level, so its spline spaces are nested, and Remark~\ref{rem:n4} relates its other steps to this model. Penalised spline fields, depth gain curves and local mean normalisation are also linear smoothers $S$, although not projections.

\begin{definition}
For a lesion region $A \subseteq M$, the absorbed share of tumour signal is
\[
\alpha_A = \frac{\one_A^\top S t}{\one_A^\top t}, \qquad \one_A^\top t \neq 0 .
\]
\end{definition}

The value 0 means the correction keeps the lesion signal, and 1 means it removes all of it. In the data we measure the same quantity as a contrast against reference pixels beside the lesion, which removes any constant offset.

The rest of this section builds on $\alpha_A$. Section~\ref{sec:leak} shows what the field takes from the tumour and how much, and Section~\ref{sec:aniso} adds the direction of the field. Sections~\ref{sec:model} and~\ref{sec:ident} show what this does to a model or a detector applied after correction, and why the image alone cannot undo it. Section~\ref{sec:sizeconf} shows how the loss turns lesion size into a hidden confounder.

\subsection{What the field takes from the tumour}\label{sec:leak}

The first result shows that the fitted field always contains part of the tumour, whatever the correction.

\begin{proposition}[Absorption]\label{prop:leak}
For any linear correction,
\[
\hat f = S(\mu + f + \varepsilon) + S t ,
\]
so the corrected image loses $St$ in addition to any error in estimating the field. For orthogonal projections $P_L$ onto nested spaces $\mathcal S_1 \subseteq \mathcal S_2 \subseteq \cdots$, the removed energy $\lVert P_L t \rVert^2$ is nondecreasing in $L$.
\end{proposition}

\begin{proof}
By \eqref{eq:model} and linearity of $S$,
\begin{align*}
\hat f &= S\ell = S(\mu + t + f + \varepsilon) = S(\mu + f + \varepsilon) + St,\\
\tilde\ell &= \ell - \hat f = (I - S)(\mu + f + \varepsilon) + (I - S)t .
\end{align*}
If $\mathcal S_L \subseteq \mathcal S_{L+1}$, then $P_{L+1}P_L = P_L$, and transposing gives $P_L P_{L+1} = P_L$. Hence
\[
\lVert P_L t\rVert^2 = \lVert P_L (P_{L+1} t)\rVert^2 \le \lVert P_{L+1} t\rVert^2 ,
\]
since $\lVert P_L x\rVert \le \lVert x\rVert$ for every $x \in \R^N$.
\end{proof}

The true field is independent of the tumour, but its estimate is not, since it contains $St$ by construction. Removing $\hat f$ therefore removes a lesion dependent quantity, and refining the field can only make this worse. Proposition~\ref{prop:leak} says that $St$ is removed but not how large it is. For a lesion of constant contrast, the next result bounds the absorbed share by the leverage of the spline space.

\begin{proposition}[Size bound]\label{prop:size}
Let $t = c\,\one_A$ with $c \neq 0$, let $S = P_B$, and let $\eta = \max_{v \in M} (P_B)_{vv}$ be the largest leverage \citep{hoaglin1978hat} of the spline space. Then
\[
0 \le \alpha_A \le \min\{1, \; |A|\,\eta\}.
\]
\end{proposition}

\begin{proof}
With $t = c\,\one_A$ and $P_B = P_B^\top = P_B^2$,
\[
\alpha_A = \frac{\one_A^\top P_B (c\one_A)}{\one_A^\top (c\one_A)} = \frac{\one_A^\top P_B \one_A}{|A|} = \frac{\one_A^\top P_B^\top P_B \one_A}{|A|} = \frac{\lVert P_B \one_A\rVert^2}{|A|} .
\]
Since $0 \le \lVert P_B \one_A\rVert^2 \le \lVert \one_A\rVert^2 = |A|$, we have $0 \le \alpha_A \le 1$. Since $P_B \succeq 0$, every $2 \times 2$ principal minor is nonnegative, so for $u, v \in M$
\[
|(P_B)_{uv}| \le \{(P_B)_{uu}(P_B)_{vv}\}^{1/2} \le \eta .
\]
Therefore
\[
\one_A^\top P_B \one_A = \sum_{u \in A}\sum_{v \in A} (P_B)_{uv} \le |A|^2 \eta
\quad\Longrightarrow\quad
\alpha_A \le |A|\,\eta .
\]
\end{proof}

For tensor product cubic splines with knot spacing $h$ on pixels of size $\delta$ in $d$ dimensions, $\eta$ is of order $(\delta/h)^d$, and the bound reads $\alpha_A \lesssim C(D/h)^d$ for a lesion of diameter $D$. Absorption is small only when the knot spacing is large relative to the lesion. This gives the first rule of the paper, and Sections~\ref{sec:mri} and~\ref{sec:us} test it on real lesions.

\begin{remark}[From projection to N4]\label{rem:n4}
N4 works on the log image, so its multiplicative field is additive as in \eqref{eq:model}. Each iteration sharpens the intensity histogram, which gives an estimate $g(\ell)$ of the log image without the field, and fits the spline to the residual $r(\ell) = \ell - g(\ell)$, so that $\hat f = S\,r(\ell)$ and the results above apply to $r(\ell)$ in place of $\ell$. If the tumour forms its own peak in the histogram, sharpening pulls tumour voxels towards that peak, little tumour contrast reaches $r(\ell)$, and absorption falls below that of the projection. If the tumour lies in the tail of a tissue peak, sharpening pulls it towards the tissue mean, the tumour passes into $r(\ell)$ almost whole, and absorption approaches that of the projection. N4 and robust fits also weight voxels, so that $S = H_W = B(B^\top W B)^{-1}B^\top W$. When the weights are constant over the lesion, Corollary~\ref{cor:n4} holds with $\eta$ replaced by the weighted leverage $\eta_W = \max_v \{W^{1/2}B(B^\top W B)^{-1}B^\top W^{1/2}\}_{vv}$, which can exceed $\eta$ where weights around the lesion are low, while low weights on the lesion itself lower absorption, as in Proposition~\ref{prop:mask}.
\end{remark}

\begin{corollary}[Size bound for an N4 step]\label{cor:n4}
Let $S = P_B$ and let one N4 iteration give $\hat f = P_B\,r(\ell)$ with $r(\ell)_v = \ell_v - g(\ell_v)$, where the sharpening map $g$ of that iteration is applied voxel by voxel, is differentiable and satisfies $0 \le g' \le 1$. For $t = c\,\one_A$, the absorbed share
\[
\alpha_A^{\mathrm{N4}} = \frac{\one_A^\top P_B\{r(\ell) - r(\ell - t)\}}{\one_A^\top t}
\quad\text{satisfies}\quad
|\alpha_A^{\mathrm{N4}}| \le \min\{1,\ |A|\,\eta\} .
\]
\end{corollary}

\begin{proof}
By the mean value theorem, for each $v$ there is $\xi_v$ with
\[
r(\ell)_v - r(\ell - t)_v = t_v - \{g(\ell_v) - g(\ell_v - t_v)\} = \{1 - g'(\xi_v)\}\,t_v = D_{vv}\,t_v, \qquad 0 \le D_{vv} \le 1 .
\]
Hence $\alpha_A^{\mathrm{N4}} = \one_A^\top P_B D \one_A / |A|$, and $D\one_A$ is supported on $A$. Then
\begin{align*}
|\one_A^\top P_B D \one_A| &= \Bigl|\sum_{u \in A}\sum_{v \in A} (P_B)_{uv} D_{vv}\Bigr| \le \sum_{u \in A}\sum_{v \in A} |(P_B)_{uv}| \le |A|^2 \eta ,\\
|\one_A^\top P_B D \one_A| &\le \lVert P_B \one_A\rVert\,\lVert D \one_A\rVert \le \lVert \one_A\rVert^2 = |A| ,
\end{align*}
using $|(P_B)_{uv}| \le \eta$ from the proof of Proposition~\ref{prop:size}, the Cauchy--Schwarz inequality and $\lVert P_B x\rVert \le \lVert x\rVert$. Dividing by $|A|$ gives the result.
\end{proof}

The bound holds for each iteration, with the sharpening map of that iteration held fixed. Across iterations the fields add, and with a nonlinear $g$ repeated fits no longer cancel as they do for a projection, where $P_B(I - P_B) = 0$. The bound for a full N4 run is therefore checked by simulation in Section~\ref{sec:mri} (Figure~\ref{fig:n4lin}).

\subsection{Anisotropic fields}\label{sec:aniso}

Proposition~\ref{prop:size} treats all directions alike, but ultrasound fields are not isotropic. Attenuation and gain act mainly along depth, while lateral variation is weaker. Corrections reflect this, ranging from fields that vary with depth alone to full two dimensional fields. The next result shows that the direction of the field matters as much as its flexibility.

Let the scanned region be a rectangular grid of $n_z$ depth rows and $n_x$ lateral columns, with pixels ordered so that depth varies fastest. A tensor product field has basis $B = B_x \otimes B_z$, with $B_x \in \R^{n_x \times p_x}$ and $B_z \in \R^{n_z \times p_z}$, and a depth only field has $B = \one_{n_x} \otimes B_z$. Write $P_x$ and $P_z$ for the projections onto the spans of $B_x$ and $B_z$, and $\eta_x$ and $\eta_z$ for their largest leverages.

\begin{proposition}[Anisotropic absorption]\label{prop:aniso}
Let $t = c\,\one_A$ with $A = \mathcal I \times \mathcal J$, a set $\mathcal I$ of columns and a set $\mathcal J$ of rows.
\begin{enumerate}
\item For a tensor product field, $\alpha_A = \alpha_x\,\alpha_z$ with $\alpha_x = \one_{\mathcal I}^\top P_x \one_{\mathcal I}/|\mathcal I|$ and $\alpha_z = \one_{\mathcal J}^\top P_z \one_{\mathcal J}/|\mathcal J|$, so that
\[
\alpha_A \le \min\{1, |\mathcal I|\eta_x\}\,\min\{1, |\mathcal J|\eta_z\}.
\]
\item If $\mathcal J$ contains every row and the constants lie in the span of $B_z$, then $\alpha_z = 1$ and $\alpha_A = \alpha_x$. A pattern that spans the full depth is limited only by its width, and it is absorbed at least as much as any lesion with the same columns.
\item For a depth only field, the fitted field is constant along each row. For any region $A$ and reference region $R$ with the same share of pixels in each row, the contrast of $\hat f$ between $A$ and $R$ is zero, so the correction leaves every such lateral contrast unchanged.
\end{enumerate}
\end{proposition}

\begin{proof}
\emph{Part 1.} With $B = B_x \otimes B_z$ and the mixed product rule $(K_1 \otimes K_2)(K_3 \otimes K_4) = K_1K_3 \otimes K_2K_4$,
\begin{align*}
B^\top B &= (B_x^\top B_x) \otimes (B_z^\top B_z), \qquad (B^\top B)^{-1} = (B_x^\top B_x)^{-1} \otimes (B_z^\top B_z)^{-1},\\
P_B &= (B_x \otimes B_z)\{(B_x^\top B_x)^{-1} \otimes (B_z^\top B_z)^{-1}\}(B_x^\top \otimes B_z^\top) = P_x \otimes P_z .
\end{align*}
Since $\one_A = \one_{\mathcal I} \otimes \one_{\mathcal J}$ and $|A| = |\mathcal I|\,|\mathcal J|$,
\[
\alpha_A = \frac{(\one_{\mathcal I} \otimes \one_{\mathcal J})^\top (P_x \otimes P_z)(\one_{\mathcal I} \otimes \one_{\mathcal J})}{|\mathcal I|\,|\mathcal J|}
= \frac{\one_{\mathcal I}^\top P_x \one_{\mathcal I}}{|\mathcal I|}\cdot\frac{\one_{\mathcal J}^\top P_z \one_{\mathcal J}}{|\mathcal J|} = \alpha_x\,\alpha_z ,
\]
and Proposition~\ref{prop:size} applied to $P_x$ and $P_z$ gives $\alpha_x \le \min\{1, |\mathcal I|\eta_x\}$ and $\alpha_z \le \min\{1, |\mathcal J|\eta_z\}$.

\emph{Part 2.} If $\mathcal J = \{1, \dots, n_z\}$ then $\one_{\mathcal J} = \one_{n_z}$, and $\one_{n_z} \in \spn(B_z)$ gives $P_z \one_{n_z} = \one_{n_z}$, so
\[
\alpha_z = \frac{\one_{n_z}^\top \one_{n_z}}{n_z} = 1, \qquad \alpha_A = \alpha_x .
\]
For a lesion $A' = \mathcal I \times \mathcal J'$ with $\mathcal J' \subseteq \mathcal J$, Part 1 and $\alpha_z(\mathcal J') \le 1$ give $\alpha_{A'} = \alpha_x\,\alpha_z(\mathcal J') \le \alpha_x = \alpha_A$.

\emph{Part 3.} With $B = \one_{n_x} \otimes B_z$, every fitted field has the form
\[
\hat f = (\one_{n_x} \otimes B_z)\hat\gamma = \one_{n_x} \otimes \psi, \qquad \psi = B_z \hat\gamma \in \R^{n_z},
\]
so $\hat f_v = \psi_{\rho(v)}$, where $\rho(v)$ is the row of pixel $v$. Let $a_k = |A \cap \mathrm{row}\,k|/|A|$ and $b_k = |R \cap \mathrm{row}\,k|/|R|$. The contrast of $\hat f$ between $A$ and $R$ is
\[
\frac{1}{|A|}\sum_{v \in A} \hat f_v - \frac{1}{|R|}\sum_{v \in R} \hat f_v = \sum_{k=1}^{n_z} \psi_k\,(a_k - b_k) = 0
\quad\text{when } a_k = b_k \text{ for all } k .
\]
\end{proof}

In B-mode ultrasound, posterior shadowing and enhancement extend from the lesion towards the bottom of the image, and they are part of the BI-RADS lexicon used to judge malignancy \citep{stavros1995solid, mendelson2013acr}. Part 2 says that a two dimensional field removes such a column whenever the column is narrow relative to the lateral knot spacing, whatever the depth knot spacing. Part 3 says that depth only correction cannot touch it. Propositions~\ref{prop:leak} to~\ref{prop:aniso} describe the corrected image. The next two subsections ask what this means for the analyses that follow correction, first for estimation and then for detection.

\subsection{Correction followed by a model}\label{sec:model}

A regression or classifier fitted to corrected images sees only the part of each feature that lies outside the field space. The next result makes this exact for linear models.

\begin{proposition}[Correction as an unpenalised spatial term]\label{prop:fwl}
Consider the linear model $y = X\beta + B\gamma + e$, with $X \in \R^{N \times q}$ and $\tilde X = (I - P_B)X$ both of full column rank. The least squares estimate of $\beta$ in this model is
\[
\hat\beta = (\tilde X^\top \tilde X)^{-1} \tilde X^\top y,
\]
which is also the estimate from regressing $y$ on the corrected features $\tilde X$ alone, with or without $B$ in the model. Under $e \sim N(0, \tau^2 I)$ its variance $\tau^2(\tilde X^\top \tilde X)^{-1}$ is no smaller than $\tau^2(X^\top X)^{-1}$ in the positive semidefinite order.
\end{proposition}

\begin{proof}
Let $Q = I - P_B$, so $Q = Q^\top = Q^2$, $\tilde X = QX$ and $B^\top Q = 0$. The normal equations of $y = X\beta + B\gamma + e$ are
\[
X^\top X\beta + X^\top B\gamma = X^\top y, \qquad B^\top X\beta + B^\top B\gamma = B^\top y .
\]
The second gives $\gamma = (B^\top B)^{-1}B^\top(y - X\beta)$. Substituting in the first,
\[
X^\top Q X \beta = X^\top Q y
\quad\Longrightarrow\quad
\hat\beta = (\tilde X^\top \tilde X)^{-1}\tilde X^\top y ,
\]
because $X^\top Q X = X^\top Q^\top Q X = \tilde X^\top \tilde X$ and $X^\top Q y = \tilde X^\top y$. This is the least squares estimate from regressing $y$ on $\tilde X$ alone, the Frisch, Waugh and Lovell result \citep{lovell1963seasonal}. In a regression of $y$ on $(\tilde X, B)$ the cross product is $B^\top \tilde X = B^\top Q X = 0$, so the normal equations separate and the coefficient of $\tilde X$ is unchanged. Under $e \sim N(0, \tau^2 I)$,
\[
\mathrm{Var}(\hat\beta) = (\tilde X^\top \tilde X)^{-1}\tilde X^\top(\tau^2 I)\tilde X(\tilde X^\top \tilde X)^{-1} = \tau^2(\tilde X^\top \tilde X)^{-1} .
\]
Finally $X^\top X - \tilde X^\top \tilde X = X^\top P_B X \succeq 0$, so $X^\top X \succeq \tilde X^\top \tilde X \succ 0$, and inversion reverses the order, $(\tilde X^\top \tilde X)^{-1} \succeq (X^\top X)^{-1}$.
\end{proof}

Fitting a model to corrected features is thus equivalent to including the most flexible spatial term the spline space allows, with no penalty. The coefficient is identified only from the part of the features outside the field space. Restricted spatial regression makes the opposite choice, and a penalised spatial term lies between the two. In the data, Proposition~\ref{prop:fwl} predicts that a coefficient estimated after correction is attenuated, that its standard error does not reflect this, and that adding a spatial term afterwards cannot restore it.

\subsection{Detectability, priors and identification}\label{sec:ident}

Proposition~\ref{prop:fwl} concerns estimation. For detection the relevant measure is the detectability index $d'$ of a matched filter, and the next result compares it when the field is known, when it is estimated jointly with a prior, and when it is removed by projection.

\begin{proposition}[Detectability]\label{prop:dprime}
Let the columns of $B$ be orthonormal on $M$ and let a known tumour pattern $t$ be detected by its matched filter. If the field has the prior $f = B\gamma$ with $\gamma \sim N(0, \omega^2 I_p)$, then
\[
d'^2_{\mathrm{oracle}} = \frac{\lVert t\rVert^2}{\sigma^2}, \quad
d'^2_{\mathrm{joint}} = \frac{\lVert (I-P_B)t\rVert^2}{\sigma^2} + \frac{\lVert P_B t\rVert^2}{\sigma^2 + \omega^2}, \quad
d'^2_{\mathrm{proj}} = \frac{\lVert (I-P_B)t\rVert^2}{\sigma^2}.
\]
\end{proposition}

\begin{proof}
For a known pattern $t$ in Gaussian noise with covariance $\Sigma$, the matched filter has $d'^2 = t^\top \Sigma^{-1} t$. With orthonormal columns, $BB^\top = P_B$, and the field prior adds $\mathrm{Var}(B\gamma) = \omega^2 P_B$, so
\[
\Sigma = \sigma^2 I + \omega^2 P_B = \sigma^2(I - P_B) + (\sigma^2 + \omega^2)P_B,
\qquad
\Sigma^{-1} = \sigma^{-2}(I - P_B) + (\sigma^2 + \omega^2)^{-1}P_B ,
\]
since $I - P_B$ and $P_B$ are orthogonal projections with $(I - P_B)P_B = 0$. Hence
\[
d'^2_{\mathrm{joint}} = t^\top \Sigma^{-1} t = \frac{\lVert (I - P_B)t\rVert^2}{\sigma^2} + \frac{\lVert P_B t\rVert^2}{\sigma^2 + \omega^2} .
\]
With the field known, $\Sigma = \sigma^2 I$ and $d'^2_{\mathrm{oracle}} = \lVert t\rVert^2/\sigma^2$. After projection, $(I - P_B)\ell$ has signal $(I - P_B)t$ and noise covariance $\sigma^2(I - P_B)$, whose generalised inverse is $\sigma^{-2}(I - P_B)$, so
\[
d'^2_{\mathrm{proj}} = t^\top (I - P_B)\,\sigma^{-2}(I - P_B)\,(I - P_B)t = \frac{\lVert (I - P_B)t\rVert^2}{\sigma^2} .
\]
\end{proof}

\begin{corollary}[Projection is the flat prior limit]\label{cor:flat}
$d'^2_{\mathrm{joint}}$ decreases to $d'^2_{\mathrm{proj}}$ as $\omega^2 \to \infty$, so linear correction is joint estimation with a flat prior on the field coefficients. For a lesion of constant contrast, $d'^2_{\mathrm{proj}} = (1 - \alpha_A)\,d'^2_{\mathrm{oracle}}$.
\end{corollary}

\begin{proof}
The second term of $d'^2_{\mathrm{joint}}$ is $\lVert P_B t\rVert^2/(\sigma^2 + \omega^2)$, which is decreasing in $\omega^2$ and tends to 0 as $\omega^2 \to \infty$, so $d'^2_{\mathrm{joint}} \downarrow d'^2_{\mathrm{proj}}$. For $t = c\,\one_A$,
\[
\lVert (I - P_B)t\rVert^2 = c^2\bigl(\one_A^\top \one_A - \one_A^\top P_B \one_A\bigr) = c^2|A|\,(1 - \alpha_A) = (1 - \alpha_A)\lVert t\rVert^2 ,
\]
and dividing by $\sigma^2$ gives $d'^2_{\mathrm{proj}} = (1 - \alpha_A)\,d'^2_{\mathrm{oracle}}$.
\end{proof}

A prior calibrated to physical non uniformity does not rescue large lesions. Non uniformity is typically 10\% to 40\%, a log range of about 0.1 to 0.34, which bounds the field per voxel. A coefficient of an orthonormal basis aggregates about $(4h/\delta)^d$ voxels, so the implied $\omega^2$ is far larger than $\sigma^2$ at clinical knot spacings, and Proposition~\ref{prop:dprime} then gives almost no gain over projection. A prior on the field therefore cannot recover what projection removes from a large lesion. The next theorem shows that no method can, if it uses only the image and the field model.

\begin{theorem}[Identification limit]\label{thm:ident}
Suppose the only data are one image $\ell$ from \eqref{eq:model}, the field model is $f \in \spn(B)$, and the lesion signal satisfies $t \in \spn(B)$. Then $(t, f)$ and $(0, f + t)$ give the same distribution of $\ell$, so no estimator separates the tumour from the field without information beyond $\ell$ and the field model.
\end{theorem}

\begin{proof}
Under $(t, f)$ and under $(0, f + t)$,
\[
\ell \sim N(\mu + t + f,\; \sigma^2 I_N) \quad\text{and}\quad \ell \sim N(\mu + 0 + (f + t),\; \sigma^2 I_N),
\]
which are the same distribution. Both pairs satisfy the field model, since $f \in \spn(B)$ and $t \in \spn(B)$ imply $f + t \in \spn(B)$. Hence $p(\ell \mid t, f) = p(\ell \mid 0, f + t)$ for every $\ell$, and $t$ is not identifiable.
\end{proof}

The separating information must come from outside the field model. Three sources are available, namely an explicit lesion model, a mask from another source, or a field space that the lesion cannot occupy. The last is quantified by Propositions~\ref{prop:size} and~\ref{prop:aniso}. The second works as follows, and it is the basis of the masked corrections in Section~\ref{sec:methods}.

\begin{proposition}[Masked fit]\label{prop:mask}
Let $W$ be diagonal with $W_{vv} = 0$ on a set $C$ and 1 elsewhere, and $\hat f_W = B(B^\top W B)^{-1}B^\top W \ell$. The absorbed signal is $B(B^\top W B)^{-1}B^\top W t$, which depends on $t$ only through its values outside $C$ and vanishes when $C$ contains the lesion.
\end{proposition}

\begin{proof}
Let $H_W = B(B^\top W B)^{-1}B^\top W$, so $\hat f_W = H_W \ell = H_W(\mu + f + \varepsilon) + H_W t$, and the absorbed signal is $H_W t = B(B^\top W B)^{-1}B^\top (Wt)$. Since
\[
(Wt)_v = t_v\,\mathbb 1\{v \notin C\},
\]
the absorbed signal depends on $t$ only through $\{t_v : v \notin C\}$. If the lesion lies in $C$, then $t_v = 0$ for all $v \notin C$, so $Wt = 0$ and $H_W t = 0$.
\end{proof}

\subsection{Size as a hidden confounder of intensity features}\label{sec:sizeconf}

Propositions~\ref{prop:size} and~\ref{prop:aniso} show that, for a fixed correction and a lesion of constant contrast, the absorbed share depends only on the lesion's geometry. This has a consequence for diagnosis.

\begin{proposition}[Size surrogate]\label{prop:surrogate}
For lesion $i$, let $G_i$ be its geometry, $C_i$ its true contrast and $Y_i$ its diagnosis, and let the corrected contrast be $\tilde C_i = \{1 - a(G_i)\}C_i$ for a fixed function $a$.
\begin{enumerate}
\item If $C_i$ is independent of $G_i$, then $E(\tilde C_i \mid G_i) = \{1 - a(G_i)\}E(C_i)$, so $\tilde C_i$ depends on geometry whenever $E(C_i) \neq 0$ and $a$ is not constant.
\item If $C_i$ is independent of $Y_i$ given $G_i$, then so is $\tilde C_i$.
\end{enumerate}
\end{proposition}

\begin{proof}
Write $\tilde C_i = \phi_{G_i}(C_i)$ with $\phi_g(c) = \{1 - a(g)\}c$.

\emph{Part 1.} Since $1 - a(G_i)$ is a function of $G_i$ and $C_i$ is independent of $G_i$,
\[
E(\tilde C_i \mid G_i) = \{1 - a(G_i)\}\,E(C_i \mid G_i) = \{1 - a(G_i)\}\,E(C_i) .
\]
If $a(g_1) \neq a(g_2)$ for some $g_1, g_2$ and $E(C_i) \neq 0$, then $E(\tilde C_i \mid G_i = g_1) \neq E(\tilde C_i \mid G_i = g_2)$.

\emph{Part 2.} For any measurable set $\mathcal U$ and diagnosis $y$,
\begin{align*}
P(\tilde C_i \in \mathcal U,\, Y_i = y \mid G_i = g)
&= P\{C_i \in \phi_g^{-1}(\mathcal U),\, Y_i = y \mid G_i = g\}\\
&= P\{C_i \in \phi_g^{-1}(\mathcal U) \mid G_i = g\}\,P(Y_i = y \mid G_i = g)\\
&= P(\tilde C_i \in \mathcal U \mid G_i = g)\,P(Y_i = y \mid G_i = g),
\end{align*}
where the second line uses $C_i \perp Y_i \mid G_i$. Hence $\tilde C_i \perp Y_i \mid G_i$.
\end{proof}

Most breast lesions are darker than the surrounding tissue, so $E(C_i) < 0$, and larger lesions lose more of their contrast. Malignant lesions tend to be larger. A corrected echogenicity feature can therefore separate benign from malignant lesions even when the uncorrected feature does not, and part 2 says that this extra separation is carried entirely by size. Adjusting for size removes it. Section~\ref{sec:methods} turns these results into the corrections and measures used in the data. The stiff fields follow Proposition~\ref{prop:size}, the depth only fields follow Proposition~\ref{prop:aniso}, the masked fits follow Proposition~\ref{prop:mask}, and the adaptive joint correction combines a lesion model, which Theorem~\ref{thm:ident} shows is needed, with a field space chosen by Proposition~\ref{prop:size}.

\section{Corrections and measures}\label{sec:methods}

This section describes the corrections compared in both modalities and how the absorbed share $\alpha_A$ of Section~\ref{sec:theory} is measured on real images, where the true field is unknown.

\subsection{MRI corrections}

We compared no correction, default N4 with four fitting levels (30 mm finest knot spacing, the common default), coarse N4 with two levels (120 mm finest knot spacing), masked N4 and an adaptive joint correction. Masked N4 runs N4, fits a voxel classifier, flags voxels with predicted probability above 0.3, dilates the flagged set and reruns N4 without them, which by Proposition~\ref{prop:mask} limits absorption to the part of the lesion the first pass misses. The adaptive joint correction (Algorithm~\ref{alg:joint}) combines an explicit lesion class with a field whose finest scale is tied to the estimated lesion size, following Theorem~\ref{thm:ident} and Proposition~\ref{prop:size}. It uses no labelled data.

\begin{algorithm}[h]
\caption{Adaptive joint correction}\label{alg:joint}
\begin{algorithmic}[1]
\State Fit a Gaussian mixture to $\ell$ with $K$ tissue classes and one bright lesion class, with $f = 0$.
\For{knot spacing $h_s \in \{4h, 2h, h\}$}
  \State Estimate the lesion diameter $\hat D$ from voxels with lesion responsibility above 0.5.
  \State Set the working spacing $h_s \leftarrow \max(h_s, \kappa \hat D)$.
  \For{a fixed number of iterations}
    \State E step: responsibilities of the $K + 1$ classes given $\ell - f$.
    \State M step: class means, variances and proportions.
    \State Field step: penalised weighted least squares fit of the residual from the tissue class means, with tissue precisions as weights and zero weight for the lesion class.
  \EndFor
\EndFor
\end{algorithmic}
\end{algorithm}

The lesion class is kept brighter than every tissue class on FLAIR by at least two tissue standard deviations, and we use $K = 3$, $h = 30$ mm and $\kappa = 2$, the factor of the size bound that keeps the knots at least twice the estimated lesion diameter. With FLAIR and contrast enhanced T1 together, the class responsibilities are shared by both contrasts, so tumour that is bright on FLAIR but dark on contrast enhanced T1, such as necrotic core, is still protected on both. The bright class suits gliomas, which are hyperintense on FLAIR. Lesions that are isointense on the sequence that defines the lesion class, or that mix bright and dark parts on it, are captured only in part. Their size is then underestimated, the knots stay finer, and absorption is larger. A lesion class defined on the contrast where the lesion stands out, or a dark lesion class, would be needed in such cases, and a stiff field chosen from an external size estimate remains the safer choice. The field step has an amplitude penalty calibrated to 40\% maximal non uniformity and a second order difference penalty.

\subsection{Ultrasound corrections}

Images were resampled to a 0.5 mm grid and analysed on the log scale. We compared a depth only B-spline field (knot spacing 10 or 20 mm), a two dimensional tensor product field (10, 20 or 40 mm), the same two dimensional field with Tukey biweight down weighting of outlying pixels, local mean normalisation in a 5 or 10 mm window, and two masked fits. The masked fits leave out an estimated lesion mask found from the image alone, either the lesion itself or the lesion extended straight down to the bottom of the image, so that the posterior column is left out too. The expert outline is never used by these corrections.

\subsection{Measuring absorption}

In both modalities, each correction is fitted twice, once on all pixels as a user would, and once with the expert lesion region (dilated, and in ultrasound with the column below it) left out. The difference of the two fields in a region, expressed as a contrast against reference pixels, is the absorbed contrast, and dividing by the contrast after the fit that leaves the lesion out gives the absorbed share. In ultrasound the regions are the lesion, a 10 mm posterior band directly below it and the full column below it, and the references are strips 1 to 5 mm beside the lesion at the same depths. The strips leave out pixels within 1 mm of the lesion and of any other annotated finding. The posterior regions use only the central 60\% of the lesion width, so that shadowing or enhancement spreading towards the lesion edges, which depends on beam geometry, falls in neither the region nor its reference. Near the side of the scan, the strip on that side is clipped to the image and the contrast uses the remaining side alone. A contrast is computed only when the region and its reference each hold at least 4 pixels, and absorbed shares are reported only for lesions with a reference contrast of at least 0.1 log units and posterior regions with at least 0.05, so that the share is not a ratio of near zero quantities. Because both fits use the same references, a reference strip that still holds some posterior signal shifts the numerator and the denominator together. By Proposition~\ref{prop:aniso}, depth only correction has absorption exactly zero for every region, whatever reference strips are used, since they lie at the same depths.

\section{MRI: adult gliomas}\label{sec:mri}

This section tests the theory in brain MRI, first in a simulation where the true field is known, which checks Propositions~\ref{prop:leak}, \ref{prop:size} and~\ref{prop:fwl} directly, and then on real volumes, where the same predictions are tested without knowing the field.

\subsection{Data}

We used the adult glioma training data of the BraTS 2023 challenge (ASNR-MICCAI BraTS 2023 GLI training data, obtained from the challenge on Synapse, syn51156910) \citep{baid2021rsna, menze2015brats, bakas2017advancing, karargyris2023medperf}. The release holds 1251 preoperative scans with FLAIR, contrast enhanced T1 and an expert segmentation of necrotic core, oedema and enhancing tumour, and includes the TCGA glioma collections with expert labels \citep{bakas2017gbm, bakas2017lgg}. The scans come from many institutions with different scanners and protocols. They were released after the standard BraTS preprocessing, which reorients the contrasts, registers them rigidly to the contrast enhanced T1 and to the SRI-24 atlas \citep{rohlfing2010sri24}, resamples them to 1 mm and removes the skull \citep{baid2021rsna, davatzikos2018captk}. In the BraTS pipeline N4 is used only to compute the registration and is not applied to the output images \citep{captk_brats}. The volumes we analysed therefore carry the intensity non uniformity of their acquisition, which is the situation a user faces when deciding whether and how to correct. We drew a random sample of 300 cases with a fixed seed and averaged the volumes to 2 mm. Tumour volume ranged from 2.8 to 250.4 ml (median 86.8 ml). The first 100 cases of the same sample were used for the simulation and for detection.

\subsection{Simulation with known fields}

The tumour shapes are real and the intensities synthetic, so the true field and the true tumour signal are known at every voxel. From each of the 100 expert segmentations we took the axial slice with the largest tumour area at 2 mm resolution, and 77 of these slices contained necrotic core. Normal brain was an ellipse with grey and white matter from a thresholded smooth random field. Tumour contrasts were the median ratios of tumour to normal brain intensity measured on 20 real adult cases: FLAIR 1.59, 1.56 and 1.75 for necrotic core, oedema and enhancing tumour, and contrast enhanced T1 0.81, 0.91 and 1.57. Noise had standard deviation 0.05 on the log scale. Two fields were used, each scaled to 40\% non uniformity: a smooth field (Gaussian smoothed noise with a 50 mm kernel plus a linear gradient) and a coil field (root sum of squares of eight receive coil sensitivities around the head), which varies faster near the surface. For detection, a logistic voxel classifier on standardised corrected FLAIR and contrast enhanced T1 and their local means was trained on 50 cases and tested on 50.

\begin{figure}[!htbp]
\centering
\includegraphics[width=\textwidth]{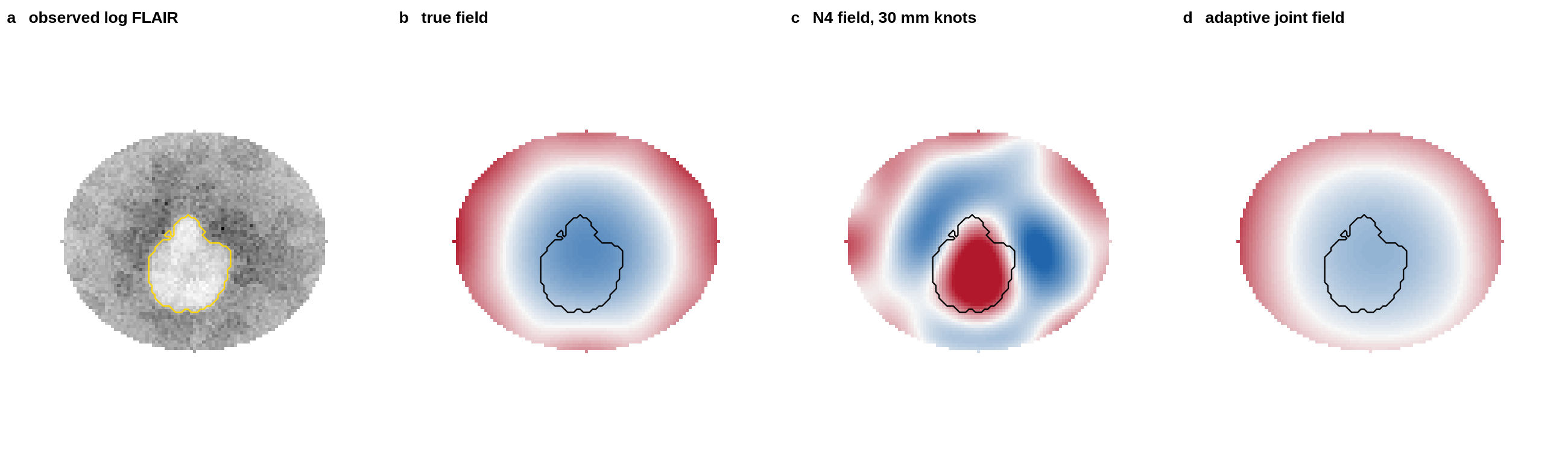}
\caption{One simulated slice on an adult tumour shape with a coil field. (a) Observed log FLAIR with the tumour outline. (b) True field. (c) N4 field at 30 mm, which contains a copy of the tumour. (d) Adaptive joint field.}\label{fig:mriexample}
\end{figure}

Figure~\ref{fig:mriexample} shows the mechanism of Proposition~\ref{prop:leak} on one case. The true field is low where the tumour lies, yet the N4 field is high there, because it has taken on the tumour. The joint field follows the true field.

\begin{table}[!htbp]
\centering
\caption{Simulation: share of necrotic core signal absorbed (median and interquartile range, 77 cases) and field error away from the tumour (median root mean square error, log units). A share slightly above 1 means that the fitted field overshoots the lesion signal.}\label{tab:mriabs}
\begin{tabular}{lcccc}
\toprule
 & \multicolumn{2}{c}{Smooth field} & \multicolumn{2}{c}{Coil field}\\
Method & Absorbed & Field error & Absorbed & Field error\\
\midrule
Linear projection, 30 mm & 1.01 (0.93, 1.06) & & 1.01 (0.93, 1.06) & \\
N4, 30 mm & 0.73 (0.17, 0.91) & 0.029 & 0.82 (0.23, 0.94) & 0.030\\
N4, 120 mm & 0.02 (0.01, 0.04) & 0.010 & 0.07 (0.04, 0.13) & 0.051\\
Joint, fixed 30 mm & 0.17 (0.13, 0.24) & 0.021 & 0.22 (0.15, 0.29) & 0.023\\
Joint, adaptive & 0.05 (0.02, 0.08) & 0.013 & 0.08 (0.04, 0.12) & 0.027\\
\bottomrule
\end{tabular}
\end{table}

\begin{figure}[!htbp]
\centering
\includegraphics[width=\textwidth]{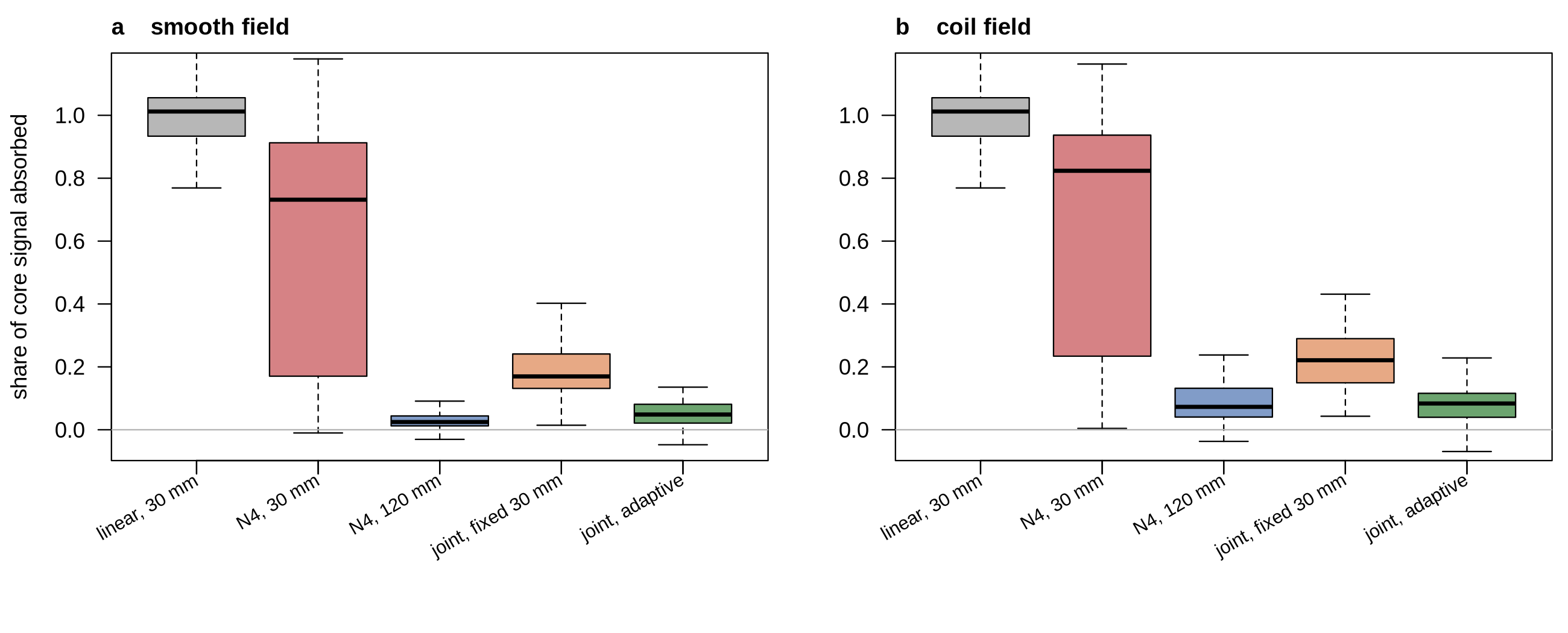}
\caption{Simulation: share of necrotic core signal absorbed, for (a) smooth and (b) coil fields.}\label{fig:mrisimabs}
\end{figure}

N4 at its default spacing absorbed a median of 73\% and 82\% of the core signal (Table~\ref{tab:mriabs}, Figure~\ref{fig:mrisimabs}). Adult tumours are large compared with 30 mm knots, so the projection \eqref{eq:proj} removed essentially all of it, and it bounded what N4 removed in all cases at 120 mm and in 90\% and 96\% of cases at 30 mm.

\begin{figure}[!htbp]
\centering
\includegraphics[width=\textwidth]{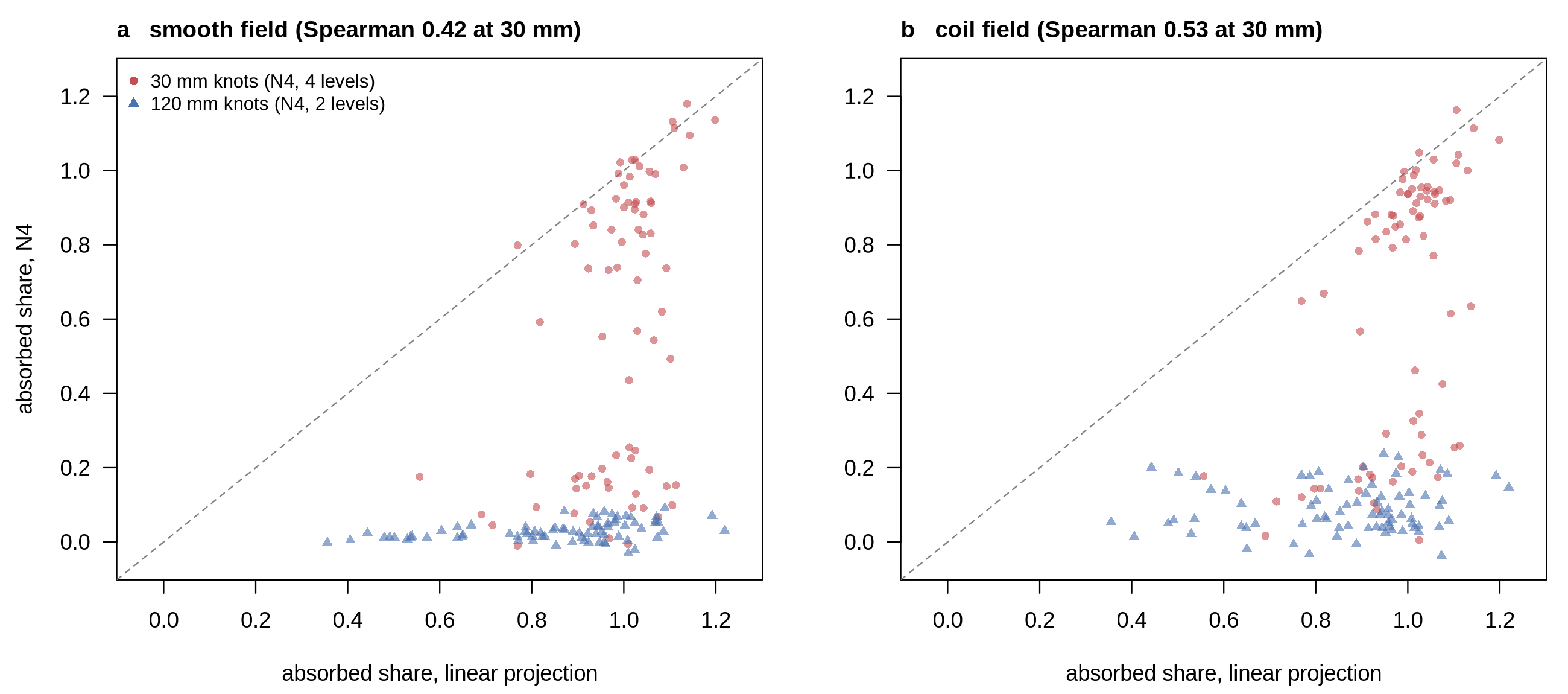}
\caption{Simulation: share of necrotic core signal absorbed by N4 against the projection onto the same spline space, one point per case, for (a) smooth and (b) coil fields. Red: 30 mm knots (N4 with four levels). Blue: 120 mm knots (two levels). Dashed line: identity.}\label{fig:n4lin}
\end{figure}

Figure~\ref{fig:n4lin} compares the two case by case, and almost every point lies on or below the identity line. At 30 mm the cases fall into two groups. Most lie close to the line near the top, where N4 removed most of the core, more than half of it in 58\% and 64\% of cases, so for tumours this large default N4 reaches the bound. A smaller group lies near the bottom, where the histogram step kept most of the tumour although the projection still removed nearly all of it, as Remark~\ref{rem:n4} describes. Because the projected values crowd near 1, the rank correlation was moderate (Spearman 0.42 and 0.53), and N4 removed a median of 0.72 and 0.85 times the projected value. At 120 mm the projection still removed a median of 0.91, while N4 removed 0.02 and 0.07, so with coarse knots N4 protects the tumour far better than the bound requires. A spacing chosen to keep the projected absorption small therefore also keeps N4 absorption small, and the bound errs on the safe side. Coarse knots protected the tumour, but under the coil field they left more field behind, with field error 0.051 against 0.027 for the adaptive joint method. The lesion class alone reduced absorption to about 20\% without removing it, as Theorem~\ref{thm:ident} predicts for lesions larger than the knot spacing. Tying the finest spacing to the estimated lesion size reduced absorption to 5\% and 8\%.

\begin{table}[!htbp]
\centering
\caption{Simulation: mean whole tumour Dice and necrotic core sensitivity on 50 test cases.}\label{tab:mridet}
\begin{tabular}{lcccc}
\toprule
 & \multicolumn{2}{c}{Smooth field} & \multicolumn{2}{c}{Coil field}\\
Method & Dice & Core & Dice & Core\\
\midrule
None & 0.873 & 0.979 & 0.881 & 0.972\\
N4, 30 mm & 0.809 & 0.726 & 0.779 & 0.662\\
N4, 120 mm & 0.940 & 0.996 & 0.904 & 0.991\\
Masked N4 & 0.902 & 0.960 & 0.891 & 0.910\\
Joint, adaptive & 0.938 & 0.993 & 0.934 & 0.993\\
Oracle & 0.939 & 0.995 & 0.938 & 0.995\\
\bottomrule
\end{tabular}
\end{table}

Detection followed absorption (Table~\ref{tab:mridet}). Default N4 was worse than no correction at all, by 0.064 (95\% bootstrap interval 0.015 to 0.111) for smooth fields and 0.102 (0.053 to 0.150) for coil fields, and it missed 27\% and 34\% of the necrotic core. Relative to default N4, the adaptive joint method raised mean Dice by 0.129 (0.093 to 0.166) and 0.155 (0.116 to 0.195), and it matched the oracle within 0.01. Coarse N4 matched it on smooth fields and fell 0.030 (0.021 to 0.040) below it on coil fields. The loss under default N4 was largest for the largest tumours, and in the largest third its Dice was 0.78 and 0.71 against 0.95 and 0.94 for the joint method.

Proposition~\ref{prop:fwl} predicts the inferential consequence. In a voxel model fitted to the training cases with the smooth field, the FLAIR coefficient was 3.41 (standard error 0.08) on oracle images and 0.38 (0.02) after default N4. The standard errors were far smaller than the change, so the model was confidently wrong about how much FLAIR matters. Adding a smooth spatial term in voxel coordinates moved the coefficient only to 0.47, because the removed component was no longer in the features.

\subsection{Real volumes}

Absorption was measured on the provided FLAIR of all 300 cases as described in Section~\ref{sec:methods}, with the expert mask dilated by 4 mm, for N4 at 30 mm and 120 mm and for the adaptive joint correction. For detection the voxel classifier was trained on 50 cases and tested on 50, on the provided images and on images with a known three dimensional coil field added at 40\% non uniformity, whose removal gives an oracle.

\begin{table}[!htbp]
\centering
\caption{Real adult volumes: share of tumour contrast absorbed on provided FLAIR (median and interquartile range).}\label{tab:mrirealabs}
\begin{tabular}{lcccc}
\toprule
Method & Necrotic core & Oedema & Enhancing & Whole tumour\\
 & (269 cases) & (300 cases) & (288 cases) & (299 cases)\\
\midrule
N4, 30 mm & 0.65 (0.36, 0.87) & 0.46 (0.32, 0.63) & 0.59 (0.32, 0.80) & 0.52 (0.33, 0.69)\\
N4, 120 mm & 0.04 (0.02, 0.07) & 0.04 (0.02, 0.07) & 0.03 (0.02, 0.06) & 0.04 (0.02, 0.07)\\
Joint, adaptive & 0.20 (0.10, 0.43) & 0.20 (0.11, 0.33) & 0.20 (0.10, 0.39) & 0.19 (0.11, 0.35)\\
\bottomrule
\end{tabular}
\end{table}

\begin{figure}[!htbp]
\centering
\includegraphics[width=\textwidth]{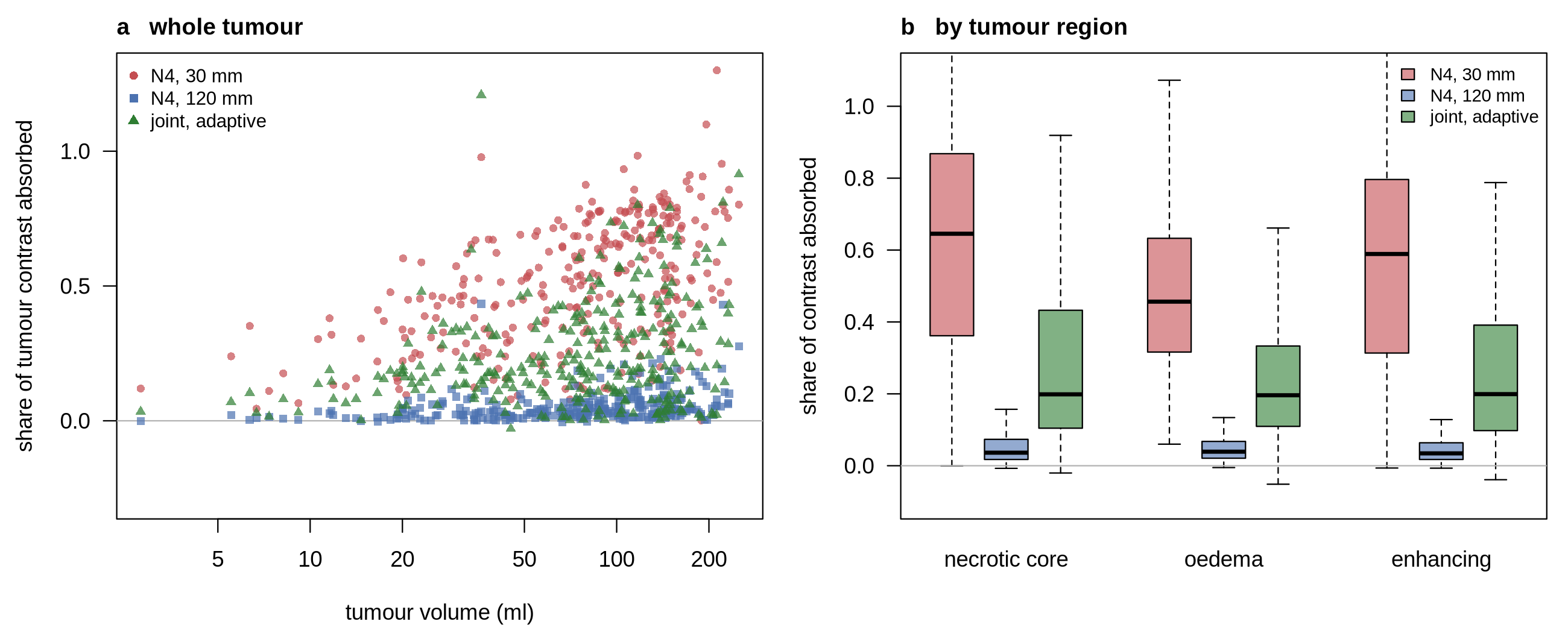}
\caption{Real adult volumes: share of tumour contrast absorbed on provided FLAIR. (a) Whole tumour against tumour volume, 299 cases. (b) By tumour region.}\label{fig:mrirealabs}
\end{figure}

Default N4 absorbed a median of 52\% of whole tumour contrast, 65\% of the necrotic core, 46\% of the oedema and 59\% of the enhancing tumour (Table~\ref{tab:mrirealabs}, Figure~\ref{fig:mrirealabs}). Absorption grew with tumour volume (Spearman $\rho = 0.50$, $p = 1.7 \times 10^{-20}$), from 0.35 in the smallest third of tumours to 0.60 and 0.67 in the middle and largest thirds, as Proposition~\ref{prop:size} predicts. N4 with 120 mm knots absorbed 3\% to 4\% in every region. The adaptive joint method reduced whole tumour absorption to 19\%, with paired median difference 0.24 against default N4 (Wilcoxon signed rank $p = 1.2 \times 10^{-48}$), and it rose only weakly with volume, from 0.16 to 0.28 across the thirds.

\begin{figure}[!htbp]
\centering
\includegraphics[width=\textwidth]{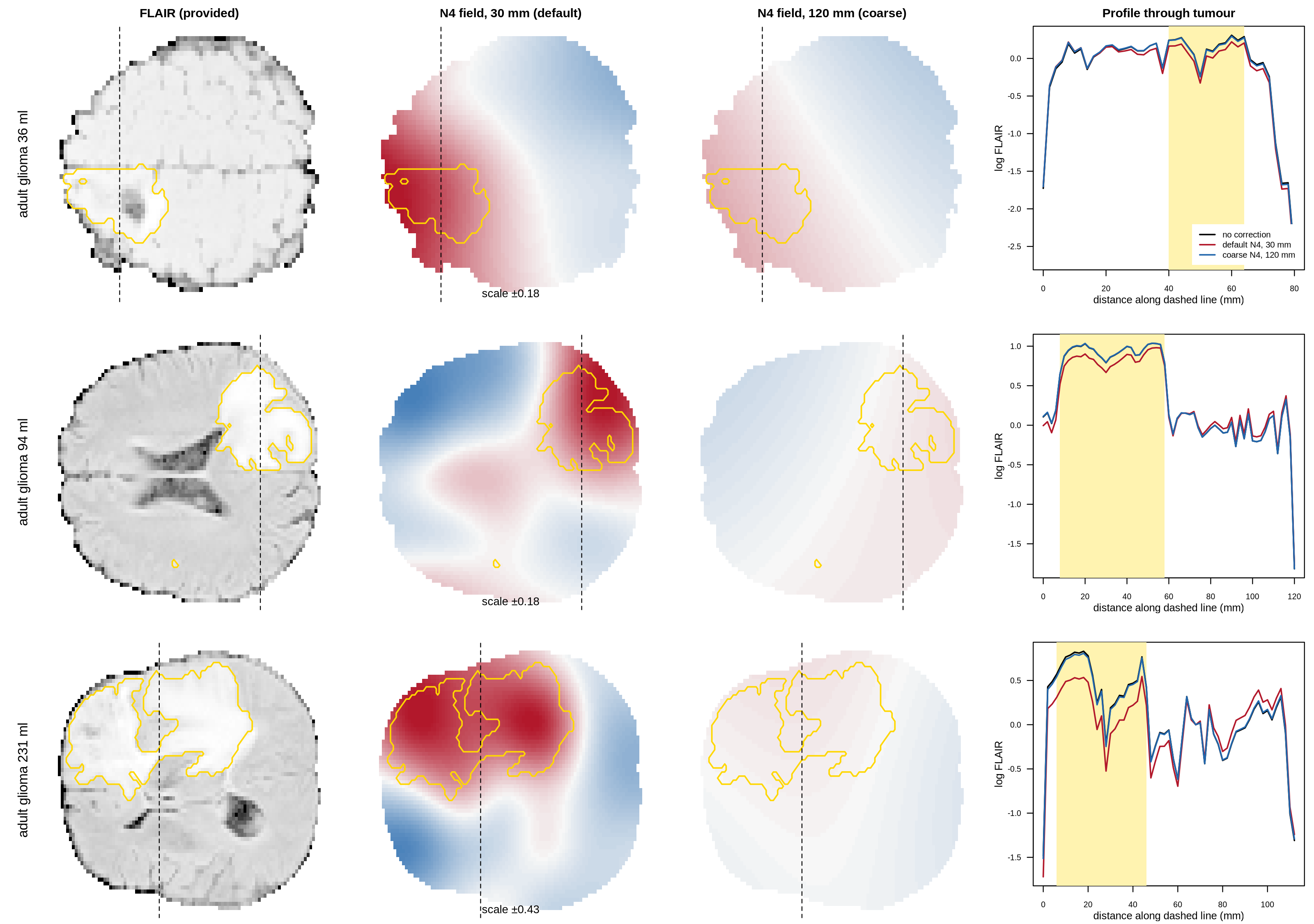}
\caption{Real adult gliomas of 36, 94 and 231 ml. From left: provided FLAIR with the expert outline, N4 field at 30 mm (default), N4 field at 120 mm (coarse) on the same colour scale, and log FLAIR along the dashed line before correction and after each field, with the tumour shaded.}\label{fig:mrirealex}
\end{figure}

Figure~\ref{fig:mrirealex} shows the effect on real volumes. In each case the N4 field is highest inside the tumour, and for the largest tumour it follows the tumour outline, as Proposition~\ref{prop:leak} predicts. Along a line through the tumour, the tumour stands out less after default correction, by about 0.3 log units in the largest case, while normal brain on the same line is almost unchanged. The coarse field is nearly flat over each tumour, and the profile after it stays close to the uncorrected one.

\begin{table}[!htbp]
\centering
\caption{Real adult volumes: mean whole tumour Dice and enhancing tumour sensitivity on 50 test cases.}\label{tab:mrirealdet}
\begin{tabular}{lcccc}
\toprule
 & \multicolumn{2}{c}{Provided images} & \multicolumn{2}{c}{Coil field added}\\
Method & Dice & Enhancing & Dice & Enhancing\\
\midrule
None & 0.466 & 0.914 & 0.458 & 0.902\\
N4, 30 mm & 0.264 & 0.779 & 0.260 & 0.756\\
N4, 120 mm & 0.501 & 0.907 & 0.483 & 0.894\\
Masked N4 & 0.325 & 0.840 & 0.316 & 0.821\\
Joint, adaptive & 0.418 & 0.866 & 0.410 & 0.861\\
Oracle & & & 0.466 & 0.914\\
\bottomrule
\end{tabular}
\end{table}

\begin{figure}[!htbp]
\centering
\includegraphics[width=0.8\textwidth]{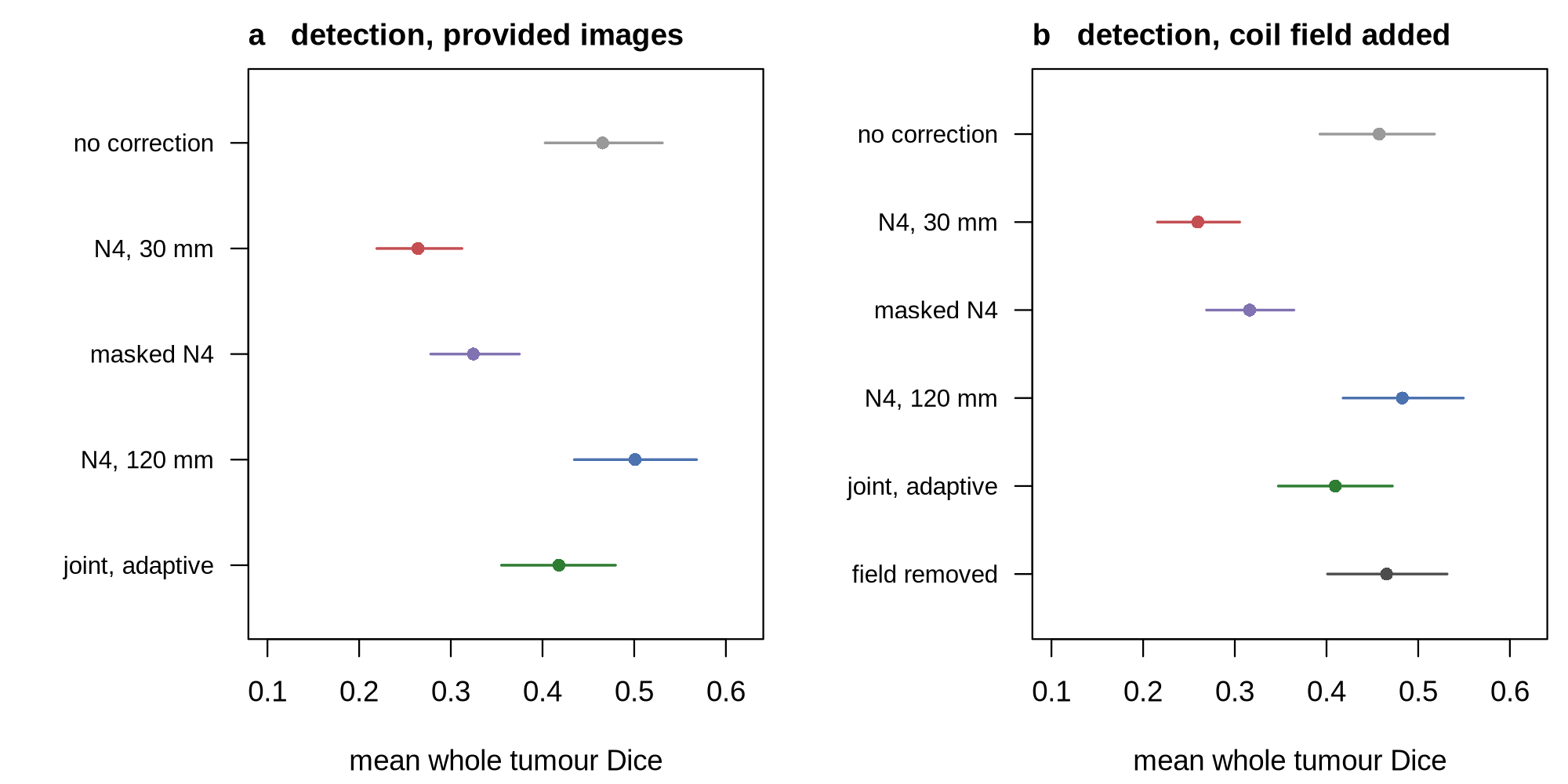}
\caption{Real adult volumes: mean whole tumour Dice with 95\% bootstrap intervals on (a) provided images and (b) images with a coil field added.}\label{fig:mrireal}
\end{figure}

The classifier is deliberately simple, a logistic model on four voxel features, so that differences between rows reflect the correction alone (Table~\ref{tab:mrirealdet}, Figure~\ref{fig:mrireal}). It labels each 2 mm voxel independently, with no shape, context or post processing, and whole tumour includes oedema, whose FLAIR intensity overlaps with normal white matter hyperintensities. Its absolute Dice, near 0.47, is therefore well below that of full segmentation networks, which reach about 0.89 for whole tumour on the BraTS test data \citep{isensee2021brats}. These are voxel level detection scores used to compare corrections, not clinical segmentation results. Default N4 was the most harmful choice. On provided images it lowered mean Dice from 0.466 to 0.264 (difference $-0.201$, 95\% interval $-0.244$ to $-0.163$), and enhancing tumour sensitivity fell from 0.914 to 0.779. Coarse N4, whose knots are wide relative to the tumours, raised Dice by 0.237 (0.202 to 0.275) over default N4 and gave the highest Dice of all, above no correction by 0.035 (0.021 to 0.051). The adaptive joint method, which needs no tuning, recovered 0.154 (0.125 to 0.186) of the 0.201 lost, about three quarters. Masked N4 recovered less, since its mask comes from a first pass on images that had already lost part of the tumour, and by Proposition~\ref{prop:mask} the part it misses is still absorbed. Adding a known coil field changed little, and the ranking of the corrections was the same. The voxel model again matched Proposition~\ref{prop:fwl}, with the FLAIR coefficient 1.18 (0.01) without correction and 0.80 (0.01) after default N4. With a smooth spatial term the two values were 1.34 and 0.96, so the term did not restore what correction had removed.

\section{Ultrasound: breast lesions}\label{sec:us}

Ultrasound adds what MRI cannot test. Its field has a direction, so Proposition~\ref{prop:aniso} makes separate predictions for the lesion and the column below it, and its clinical labels allow a test of the size confounding of Proposition~\ref{prop:surrogate}.

\subsection{Data}

The BrEaST dataset \citep{pawlowska2024breast}, distributed by The Cancer Imaging Archive under a CC BY 4.0 licence \citep{pawlowska2024tcia, clark2013tcia}, contains 256 B-mode breast scans. We used the 252 images that contain a lesion, with expert outlines and clinical annotations, 154 benign and 98 malignant. Posterior features were labelled as none (159), shadowing (50), enhancement (36) or combined (7). Median lesion width was 12.8 mm (interquartile range 8.0 to 19.6) and median height 9.5 mm (5.9 to 13.5), in images with median width 43 mm.

\subsection{Absorption and the anisotropy prediction}

\begin{figure}[!htbp]
\centering
\includegraphics[width=\textwidth]{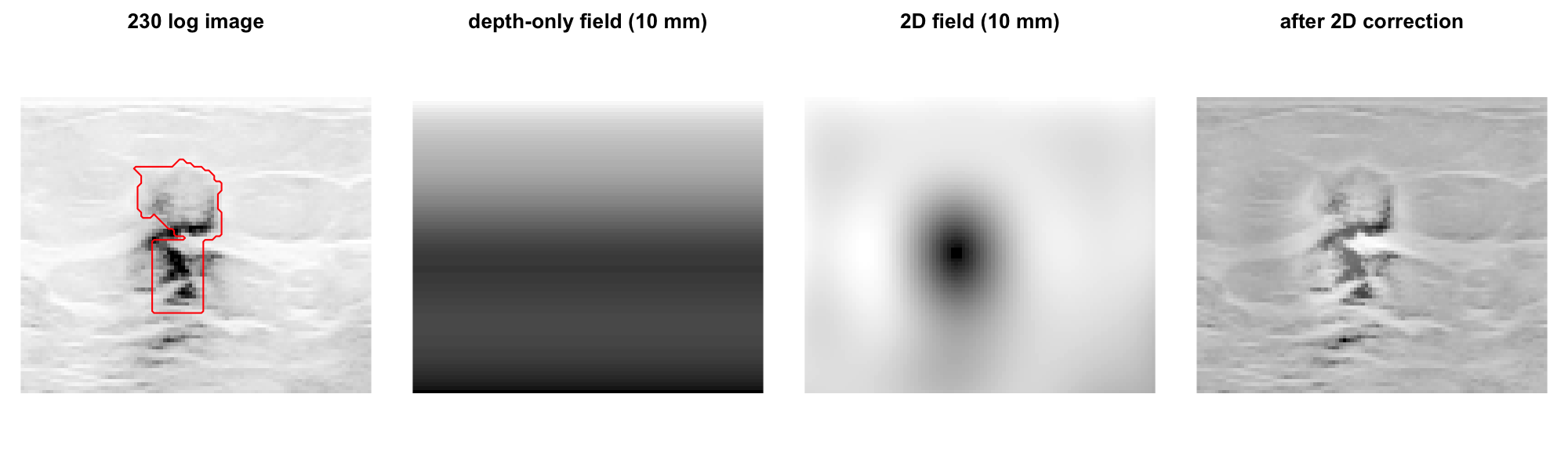}
\caption{One ultrasound image with posterior shadowing. From left: log image with the expert outline, depth only field at 10 mm, two dimensional field at 10 mm, and the image after two dimensional correction.}\label{fig:usexample}
\end{figure}

\begin{table}[!htbp]
\centering
\caption{Ultrasound: median share absorbed in the lesion (252 images), in the 10 mm posterior band and in the full column below the lesion (images with shadowing or enhancement).}\label{tab:usabs}
\begin{tabular}{lccccc}
\toprule
 & & \multicolumn{2}{c}{Posterior band} & \multicolumn{2}{c}{Full column}\\
Correction & Lesion & Shadowing & Enhancement & Shadowing & Enhancement\\
\midrule
Depth only, 10 mm & 0.01 & 0.00 & 0.00 & 0.00 & 0.00\\
Depth only, 20 mm & 0.00 & 0.00 & 0.00 & 0.00 & 0.00\\
2D, 10 mm & 0.48 & 0.89 & 0.68 & 0.87 & 0.90\\
2D, 20 mm & 0.10 & 0.44 & 0.14 & 0.48 & 0.40\\
2D, 40 mm & 0.03 & 0.13 & 0.07 & 0.14 & 0.09\\
Robust 2D, 10 mm & 0.33 & 0.82 & 0.68 & 0.86 & 0.87\\
Local normalisation, 5 mm & 0.67 & 0.89 & 0.89 & 0.90 & 0.91\\
Local normalisation, 10 mm & 0.33 & 0.68 & 0.64 & 0.69 & 0.68\\
Masked 2D, 10 mm & 0.04 & 0.54 & 0.81 & 0.49 & 0.88\\
Column masked 2D, 10 mm & 0.03 & 0.28 & 0.59 & 0.30 & 0.78\\
Column masked 2D, 20 mm & 0.00 & 0.06 & 0.14 & 0.06 & 0.17\\
\bottomrule
\end{tabular}
\end{table}

\begin{figure}[!htbp]
\centering
\includegraphics[width=\textwidth]{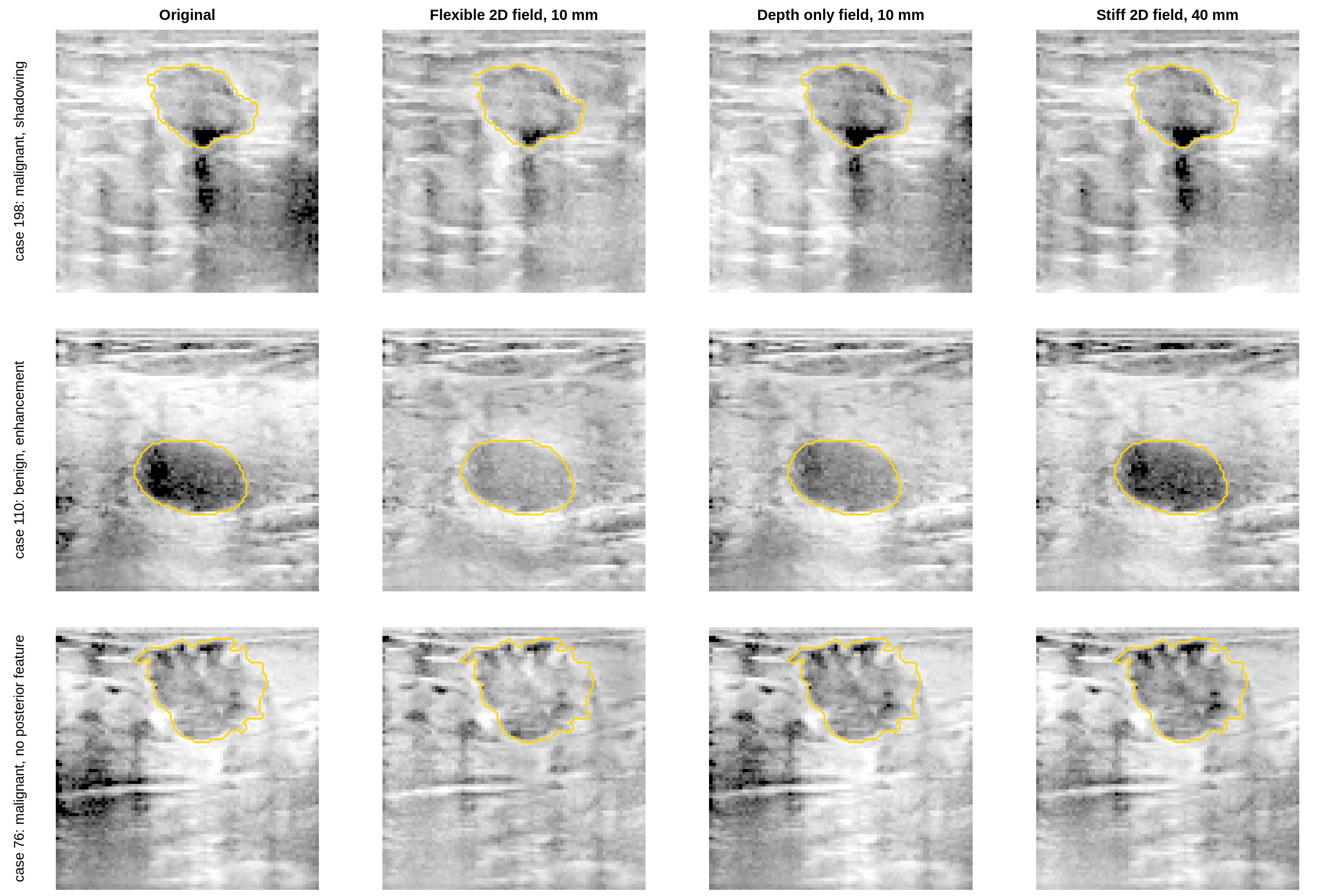}
\caption{Three BrEaST images under three corrections, each row on one grey scale. Yellow: expert outline.}\label{fig:usrealex}
\end{figure}

Figure~\ref{fig:usexample} shows the pattern on one image. The two dimensional field forms a dark spot at the lesion and its shadow, and the corrected image has lost much of both, while the depth only field is flat across each row. Figure~\ref{fig:usrealex} shows three more lesions, one with posterior shadowing, one with posterior enhancement and one with no posterior feature. The flexible field fades each lesion and removes the shadow and the enhancement below it, while the depth only and stiff fields keep the lesion and its posterior features as they appear in the original image.

\begin{figure}[!htbp]
\centering
\includegraphics[width=\textwidth]{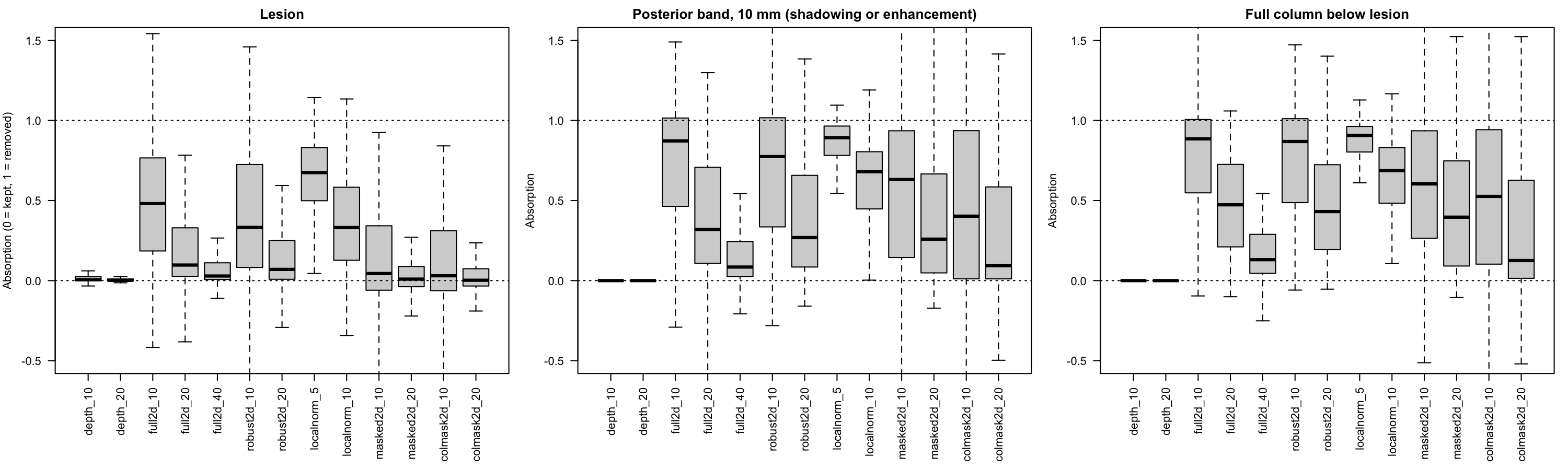}
\caption{Ultrasound: absorption in the lesion, the posterior band and the full column, by correction.}\label{fig:usabs}
\end{figure}

Table~\ref{tab:usabs} and Figure~\ref{fig:usabs} confirm Proposition~\ref{prop:aniso}. Depth only fields removed nothing from any region, as part 3 requires. A two dimensional field at 10 mm removed a median of 48\% of lesion contrast and 87\% to 90\% of the column below the lesion. In the 78 images with labelled shadowing or enhancement and a clear posterior contrast, the paired median difference in band absorption between the two dimensional and depth only fields at 10 mm was 0.87 (Wilcoxon $p = 1.3 \times 10^{-11}$), and at 20 mm it was 0.32 ($p = 1.2 \times 10^{-9}$, 80 images). As part 2 predicts, the posterior column was absorbed far more than the lesion at every two dimensional spacing, for example 0.48 against 0.10 at 20 mm. Down weighting outliers did not prevent this, and local normalisation, which is common in ultrasound software, was the most damaging correction. Leaving out an estimated lesion mask, found from the image alone, kept the lesion (absorption 0.04 against 0.48), and extending that mask to the bottom of the image cut absorption of the shadowing column from 0.87 to 0.30 at 10 mm and to 0.06 at 20 mm.

\begin{figure}[!htbp]
\centering
\includegraphics[width=0.6\textwidth]{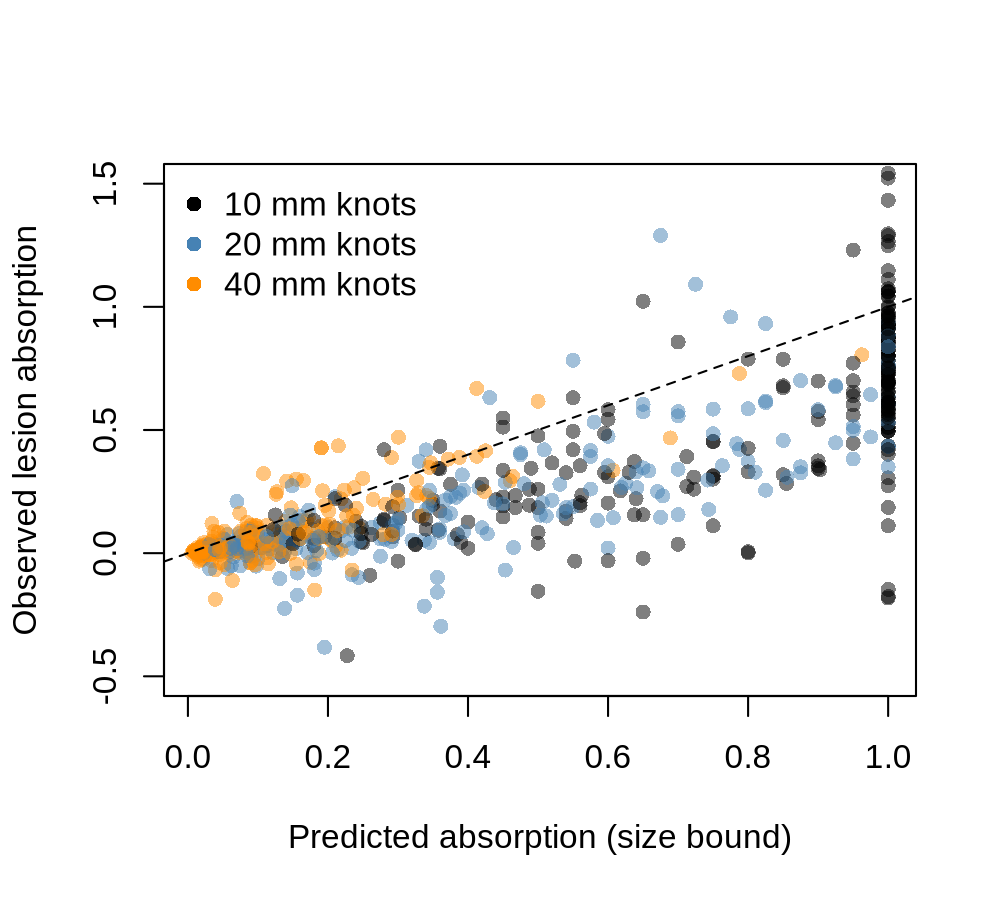}
\caption{Ultrasound: observed lesion absorption against the prediction $\min(1, w_x/h)\min(1, w_z/h)$ for two dimensional fields, where $w_x$ and $w_z$ are lesion width and height, with the identity line.}\label{fig:ustheory}
\end{figure}

The bound of Proposition~\ref{prop:aniso}, evaluated as $\min(1, w_x/h)\min(1, w_z/h)$ for a lesion of width $w_x$ and height $w_z$, tracked observed lesion absorption image by image (Figure~\ref{fig:ustheory}). The Spearman correlation was 0.77, 0.80 and 0.66 for two dimensional fields at 10, 20 and 40 mm. The points follow the identity line from small to large lesions, across all three spacings.

\subsection{Stress test with a known field}

To score how well each correction removes a real field, we added a known log gain field to every image, made of depth gain steps, a focal zone band and lateral fall off towards the edges of the beam, with standard deviation 0.10 inside the scan. Table~\ref{tab:usstress} reports the field remaining away from the lesion and the share of lesion and column contrast retained, where 1 is ideal.

\begin{table}[!htbp]
\centering
\caption{Ultrasound stress test: median field error away from the lesion (log units) and median share of lesion and column contrast retained.}\label{tab:usstress}
\begin{tabular}{lccc}
\toprule
Correction & Field error & Lesion retained & Column retained\\
\midrule
None & 0.103 & 0.92 & 0.96\\
Depth only, 10 mm & 0.074 & 0.92 & 0.97\\
2D, 10 mm & 0.013 & 0.60 & 0.10\\
2D, 20 mm & 0.029 & 0.87 & 0.43\\
2D, 40 mm & 0.049 & 1.00 & 0.87\\
Masked 2D, 10 mm & 0.042 & 0.97 & 0.36\\
Column masked 2D, 10 mm & 0.075 & 1.00 & 0.56\\
2D, 20 mm, expert mask left out & 0.028 & 0.98 & 0.90\\
\bottomrule
\end{tabular}
\end{table}

The fixed fields trace a trade off. A flexible field removes the added field well but takes most of the column with it, and a stiff field keeps the lesion and column but leaves more field behind. Depth only correction keeps everything but removes only the depth part of the field. Leaving out the lesion and its column from a 20 mm fit breaks the trade off, with field error 0.028, 98\% of the lesion and 90\% of the column retained, which is what Proposition~\ref{prop:mask} predicts for a mask that covers the lesion. Masks estimated from the image alone, with no expert input, already kept 97\% to 100\% of the lesion contrast.

\subsection{Choosing the stiffness}

For a linear smoother, the field fitted to the image plus a planted lesion equals the field fitted to the image plus the field fitted to the planted lesion alone. Planting synthetic lesions and measuring how much of them a correction removes therefore computes the quantity bounded by Proposition~\ref{prop:size} exactly, without any image data. We used this to choose, for each image, the most flexible two dimensional field between 10 and 60 mm that removes at most 10\% of planted lesions 10 and 20 mm wide with their columns, and the stiffest field when none did. Median planted lesion absorption fell from 0.78 at 10 mm to 0.11 at 60 mm, so in most images even the stiffest field stayed just above the target. The calibration chose 60 mm in 219 of 252 images, and the bound alone chose 60 mm in all of them. The theory and the calibration therefore agree in most images, so the bound alone gives the stiffness without any computation on the image. Against a fixed 40 mm field, the chosen stiffness kept more of the lesion contrast (median error in retained contrast 0.043 to 0.048 against 0.066, $p \le 9.2 \times 10^{-5}$) and more of the column contrast (median error 0.170 to 0.173 against 0.196, $p \le 0.028$), at the cost of more field left behind (median field error 0.064 to 0.066 against 0.049).

\subsection{Size as a hidden confounder of echogenicity}

\begin{figure}[!htbp]
\centering
\includegraphics[width=\textwidth]{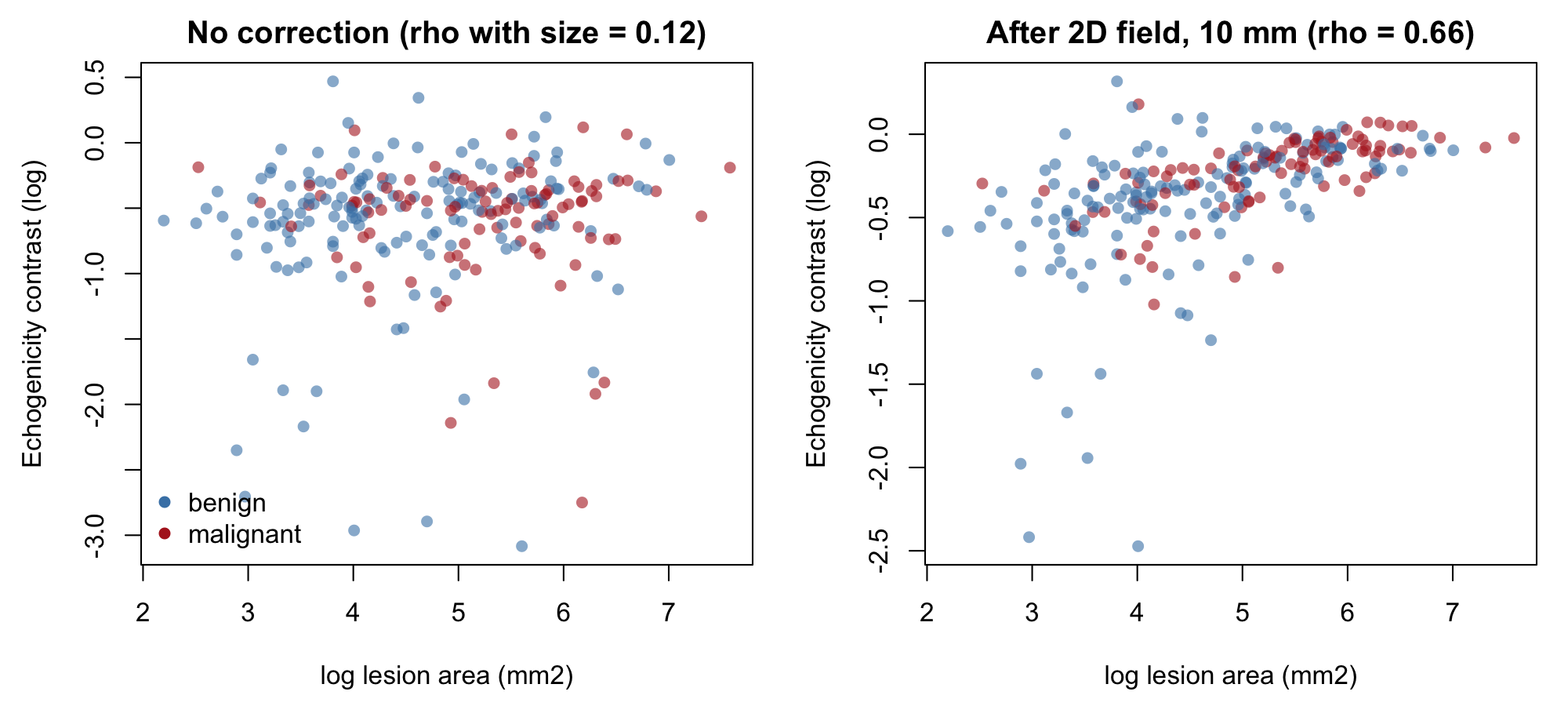}
\caption{Echogenicity contrast against log lesion area, before correction and after a two dimensional field at 10 mm.}\label{fig:ussize}
\end{figure}

Before correction, lesion echogenicity contrast was nearly unrelated to lesion size (Spearman 0.12) and did not separate benign from malignant lesions (AUC 0.51). After a two dimensional field at 10 mm, its correlation with size rose to 0.66 (Figure~\ref{fig:ussize}) and its AUC to 0.66. Local normalisation at 5 mm gave the same pattern (correlation 0.63, AUC 0.66), while depth only correction left both unchanged (0.15 and 0.52). Lesion size alone had a cross validated AUC of 0.78. Adding the corrected features to size gave no gain (change in cross validated AUC $-0.002$, likelihood ratio $p = 0.13$), and corrected echogenicity was not associated with diagnosis given size ($p = 0.19$). This is Proposition~\ref{prop:surrogate}. Large lesions lost more of their dark contrast, malignant lesions were larger, and the corrected feature became diagnostic only through size.

\subsection{Detection}

To see the clinical effect, we trained a lesion detector with 5 fold cross validation by image. The detector is a fixed tool for measuring the effect of correction, not a contribution of the paper. It combines a logistic pixel model on multiscale features of the corrected image, a Potts type Markov random field prior, as in the model of \citet{zhang2001segmentation}, fitted here by mean field iterations, selection of the single patch with the largest probability mass, and hysteresis growth from that patch with a cut that stops growth into a narrow posterior shadow. Only the correction differed between runs. Dice is computed per pixel against the expert outline, and the detector keeps one patch per image, so an image where it picks the wrong patch scores close to 0. Absolute Dice therefore reflects both whether the lesion is found and how well it is outlined, which is why Table~\ref{tab:usdet} also reports the hit rate and Dice among found lesions. Speckle and the fuzzy margins of many breast lesions further limit a pixel model without learned shape. The values are not comparable with dedicated segmentation networks, and only the differences between corrections are of interest.

\begin{table}[!htbp]
\centering
\caption{Ultrasound detection over 252 images: median pixel Dice with a paired Wilcoxon test against the 2D field at 40 mm, share of images where the detected patch overlaps the expert lesion (hit rate), and median Dice among those images.}\label{tab:usdet}
\begin{tabular}{lcccc}
\toprule
Correction & Median Dice & $p$ & Hit rate & Dice when hit\\
\midrule
2D, 40 mm & 0.56 & & 0.73 & 0.69\\
Depth only, 10 mm & 0.55 & 0.35 & 0.77 & 0.66\\
2D, 10 mm & 0.41 & $2.3 \times 10^{-6}$ & 0.72 & 0.56\\
None & 0.43 & $8.4 \times 10^{-8}$ & 0.67 & 0.64\\
\bottomrule
\end{tabular}
\end{table}

A stiff two dimensional field or a depth only field gave the best detection (Table~\ref{tab:usdet}), and the two did not differ. A flexible field lowered median Dice from 0.56 to 0.41, below the level of no correction. It found the lesion about as often as the stiff field, but outlined it less well, with median Dice 0.56 against 0.69 when the lesion was found, as expected when correction removes part of the lesion contrast. The ranking is the one the theory predicts. Some correction helps because the gain field is real, and a correction that cannot reach the lesion keeps the signal the detector needs.

\section{Discussion}\label{sec:disc}

Intensity correction is usually treated as preprocessing, outside the statistical model. The results here show that it is part of the model. Correction projects the image away from a smooth subspace, which is equivalent to fitting an unpenalised smooth spatial term, and the share of tumour signal it removes is governed by lesion size relative to the field's flexibility, direction by direction. In two modalities with different physics and different nuisance fields, the same predictions held. Default correction removed about half of the lesion contrast, 52\% of whole tumour contrast and 65\% of the necrotic core in adult brain MRI and 48\% of the lesion and almost all of the posterior column in breast ultrasound. The loss grew with lesion size, and in ultrasound it tracked the size bound image by image. A field that varies with depth alone removed nothing lateral, exactly as the anisotropic result requires.

The size artefact deserves attention beyond these two datasets. After flexible correction, an intensity feature that carried no diagnostic information acquired an AUC of 0.66, entirely through its new dependence on lesion size. Radiomic studies routinely correct images before extracting intensity features and routinely report their diagnostic accuracy. Proposition~\ref{prop:surrogate} shows that some of that accuracy can be size measured indirectly, and it gives a direct check, which is to report whether a feature adds anything once lesion size is in the model.

The remedies follow from the identification limit. When a lesion lies in the field space, the image alone cannot separate them, so the separating information must come from a lesion model, a mask, or a field space the lesion cannot occupy. All three worked. A knot spacing of at least twice the lesion diameter in MRI, and a stiff or depth only field in ultrasound, kept the tumour signal and gave the best detection. A mask that covers the lesion and its posterior column removed the field as well as the same 20 mm fit without a mask while keeping 90\% of the column. The adaptive joint method for MRI came within 0.01 Dice of the oracle in simulation and recovered about three quarters of the loss caused by default N4 on real volumes, without labelled data or tuning. The stiffness rule given by the size bound matched the stiffness chosen by calibration in most images, so it can be applied directly from the expected lesion size.

These results translate into rules that can be applied in any imaging pipeline today, with existing software and no labelled data. The first is to choose the stiffness of the correction from the size of the lesions to be analysed, not from a software default. The size bound gives the rule directly. For a lesion of width $w_x$ and height $w_z$, a two dimensional field with knot spacing $h$ removes at most about $\min(1, w_x/h)\min(1, w_z/h)$ of its contrast, so keeping the loss below 10\% needs a spacing of about three times the lesion diameter. For a 20 mm breast lesion this gives about 60 mm, the spacing that calibration with planted lesions chose in 219 of 252 images. For adult gliomas of 87 ml, the median in our cohort and about 5.5 cm across, the three dimensional form of the bound needs about twice the diameter, so 110 mm or more, which in N4 means two fitting levels (120 mm) instead of the default four (30 mm). On real adult volumes this single change raised whole tumour Dice from 0.26 to 0.50 and sensitivity for enhancing tumour from 0.78 to 0.91.

The second rule is to check what the correction removes before trusting the corrected image. The check needs only a rough outline of the lesion, drawn by hand or taken from a first detection pass. The correction is fitted twice, once on the whole image and once with the outline left out, and the difference between the two fields inside the lesion is the share of tumour contrast that the default fit removes. If it is more than about 10\%, the field should be made stiffer or the outline kept out of the final fit. This check takes seconds per image, and it turns an invisible loss into a number that can be reported with the analysis.

In ultrasound the direction of the field matters as much as its stiffness. Gain and attenuation act along depth, and a field that varies with depth alone removes them while leaving every lateral contrast exactly as acquired, including the posterior shadowing and enhancement used in BI-RADS assessment. Flexible two dimensional fields and local normalisation with windows of 5 to 10 mm, which are common in post processing and in preprocessing for machine learning, removed most of these features. Depth only correction should therefore be the default for B-mode images, and any further two dimensional correction should use knots wider than the lesion and its shadow. With these choices, median detection Dice rose from 0.41 under a flexible field to 0.55 and 0.56, with no change to the detector.

The third rule concerns diagnostic and radiomic studies. Because a flexible correction removes more contrast from larger lesions, a corrected intensity feature can predict malignancy through size alone, as echogenicity did here, rising from an AUC of 0.51 to 0.66. Any intensity feature measured after correction should be reported together with lesion size, with and without adjustment for size, and the correction settings should be stated with the results. This protects studies from biomarkers that disappear at external validation and makes results comparable across centres that use different software defaults.

The rules matter most where the default settings are fixed by others. Public challenges and shared datasets such as BraTS release registered images and leave intensity correction to each user, many of whom apply N4 at its default setting before training segmentation networks or extracting radiomic features, and software packages apply their default spacing unless the user changes it. Setting the field stiffness from lesion size, preferring depth only correction in ultrasound and reporting the size adjusted accuracy of intensity features at these points would carry the benefit to every study built on them. For clinicians and imaging researchers, the benefit is direct. Detection and segmentation tools see more of the tumour, especially large and irregular tumours, which lose the most under default correction, and imaging biomarkers taken forward to clinical testing are less likely to be artefacts of preprocessing.

The same mechanism reaches decisions made after diagnosis, wherever automated tools measure the tumour, and the results point to six places where these rules can help. First, in surgical planning for brain tumours, software outlines the tumour and its subregions, and a faded tumour gives a smaller or patchy outline, which in our data showed as a lower sensitivity for enhancing tumour and necrotic core. Second, extent of resection is estimated by comparing outlines before and after surgery, and a correction that removes more from larger tumours makes part of the measured change a product of preprocessing. Third, automatic contours are often the starting point for radiotherapy target volumes, and a contour that misses the tumour edge must be found and corrected by hand. Fourth, response to treatment is judged by change in tumour size over time, and because absorption depends on size, a shrinking tumour loses less contrast than it did before treatment, which can distort automated volume tracking. Fifth, in breast ultrasound, posterior shadowing is one of the features used to decide whether a lesion needs biopsy, and depth only correction keeps it for computer aided tools, while flexible correction can erase it. Sixth, radiomic features are being developed to predict prognosis and tumour type before treatment, and reporting them with and without adjustment for size prevents a preprocessing artefact from being carried forward as a biomarker.

The study has some limitations. The theory treats correction as a projection. For N4 it bounds each iteration under the condition of Corollary~\ref{cor:n4}, and the accumulation over iterations was checked by simulation rather than proved. Detection was measured with simple classifiers, chosen so that differences reflect the correction alone, so their absolute Dice values are voxel or pixel level detection scores and not clinical segmentation accuracy. Each modality was studied on one public dataset, and the adaptive joint method assumes a lesion that is bright on FLAIR. On real MRI volumes the adaptive joint method recovered most of the loss but did not outperform a stiff N4 field. A natural next step is to repeat the detection comparison with a deep segmentation network such as nnU-Net \citep{isensee2021nnunet}, trained on images corrected with default and with stiff settings, to measure how much of the gain carries over to the tools used in practice.

The same mechanism applies wherever a smooth background is estimated from an image that contains the object of interest, including beam hardening correction in computed tomography, background modelling in positron emission tomography and harmonisation of radiomic features across scanners. The theory and the checks given here carry over directly to those settings.

\section*{Declarations}

\subsection*{Ethics approval}
This study is a secondary analysis of publicly available, de-identified data, and no ethics approval was required.

\subsection*{Data availability}
The BraTS 2023 adult glioma training data are available from the BraTS 2023 Challenge on Synapse (syn51156910) under a CC BY-NC 4.0 licence, after registration and acceptance of the data use terms. The BrEaST breast ultrasound data are available from The Cancer Imaging Archive (\url{https://doi.org/10.7937/9WKK-Q141}) under a CC BY 4.0 licence.

\subsection*{Competing interests}
The author declares no competing interests.

\subsection*{Acknowledgements}
Data used in this publication were obtained as part of the Brain Tumor Segmentation (BraTS) Challenge project through Synapse ID: syn51156910. We thank the BraTS challenge organisers and the authors of the BrEaST dataset for making their data public.

\bibliographystyle{plainnat}

\end{document}